\documentclass[11pt,a4paper]{article}
\usepackage[margin=26mm,top=24mm,bottom=25mm,footskip=12mm]{geometry}
\ifdefined\pdfminorversion\pdfminorversion=7\fi
\usepackage[T1]{fontenc}
\usepackage{amsmath,stix2,graphicx,booktabs}
\usepackage{microtype}
\usepackage{enumitem,placeins}
\usepackage[font=small,labelfont=bf]{caption}
\usepackage{xurl}
\usepackage[hidelinks,unicode]{hyperref}
\usepackage{apacite}
\setlist[itemize]{nosep,leftmargin=1.5em}
\hypersetup{pdftitle={Advances in Coherent and Incoherent MIMO Implementations for Multistatic Meteor Radars: The SIMONe Global Network},pdfauthor={J. L. Chau, M. Clahsen, J. M. Urco, T. Renkwitz, D. Huyghebaert}}

\begin{document}

\begingroup\linespread{1.085}
\small
\begin{center}
{\LARGE\bfseries Advances in Coherent and Incoherent MIMO\\Implementations for Multistatic Meteor Radars:\\The SIMONe Global Network\par}
\medskip
{\large J. L. Chau\textsuperscript{1}, M. Clahsen\textsuperscript{1}, J. M. Urco\textsuperscript{2,1}, T. Renkwitz\textsuperscript{1}, D. Huyghebaert\textsuperscript{1}\par}
\smallskip
{\small
\textsuperscript{1}Leibniz Institute of Atmospheric Physics at the University of Rostock, Kühlungsborn, Germany.\par
\textsuperscript{2}Departamento de Ingeniería, Pontificia Universidad Católica del Perú, Lima, Peru.\par
\smallskip
Corresponding author: J. L. Chau, \href{mailto:chau@iap-kborn.de}{chau@iap-kborn.de}\par}
\end{center}

\newcommand{\frontheading}[1]{\par\bigskip\noindent{\large\bfseries #1}\par\smallskip\noindent}
\frontheading{Key Points}
\begin{itemize}[itemsep=3pt]\raggedright
\item Coupling transmitter and receiver phase measurements with range reduces directional ambiguity in multistatic radar.
\item At low elevation, coupled estimates of Falcon~9 trail altitude followed the optical tracks more closely than transmitter-only estimates.
\item Iterative decoding reveals weaker echoes. Saving selected spectra uses 90 to 98 percent less storage than recording raw complex voltages.
\end{itemize}

\frontheading{Abstract}
Specular meteor radars require reliable echo locations and broad sampling to resolve winds in the mesosphere and lower thermosphere. We evaluate coherent and incoherent multiple-input multiple-output (MIMO) processing in the Spread Spectrum Interferometric Multistatic Meteor Radar Observing Network (SIMONe). SIMONe operates at multiple sites. Each transmitter--receiver site pair forms a link. For a multistatic link, we compare multiple-input single-output (MISO), single-input multiple-output (SIMO), and independent transmitter--receiver angle estimates with coupled MIMO, which fits both phase geometries subject to the measured bistatic range. During the February 2025 Falcon~9 re-entry over northern Germany, the coupled locations follow the optical ground track more consistently than the single-array solutions at low elevation. The coupled altitudes also agree more closely with the optical tracks than the transmitter-only estimates. Of the January 2023 specular meteor echoes, 240,667 meet the signal-to-noise ratio (SNR), elevation and altitude criteria with coupled MIMO (at least 3~dB, at least $10^\circ$ and 70--110~km, respectively). Coupled MIMO thus retains 3.7\% more detections than MISO and 4.7\% more than SIMO and samples the region more continuously. Hourly wind estimates remain similar across modes; their agreement alone does not quantify the effect of coupled MIMO processing. Separately, iterative decoding of two simultaneous transmitters suppresses cross-code sidelobes, and sparse complex spectra compression (SCSC) preserves channel phase and amplitude at selected bins while using approximately 90--98\% less storage than continuous recording of raw complex voltages. These results demonstrate complementary gains in echo geolocation, network sampling, and retention of non-meteor echoes.

\frontheading{Plain Language Summary}
Meteor radars observe ionized trails left by meteors to measure winds approximately 70--110~km above Earth. SIMONe uses transmitting and receiving antennas at different sites. We compare four ways to locate an echo. The first two use the transmitter antennas or the receiver antennas alone. The third estimates directions at the two sites independently. The fourth combines both directions with the measured travel distance of the transmitted signal to find a single location. We first compare the four methods using radar echoes from plasma trails left by a Falcon~9 upper stage during re-entry over northern Germany. Optical observations provide an independent view of the flight path. We then compare the fourth method with the two single-site direction estimates using meteor echoes. Combining both directions and the travel distance gives more usable detections over a wider area, while all three methods give similar hourly winds. We also show how to separate simultaneous transmissions and save selected radar spectra for later analysis without continuously storing all measured voltages.

\par\endgroup
\clearpage

\section{Introduction}

Specular meteor radars (SMRs) measure winds in the mesosphere and lower thermosphere (MLT) from the Doppler velocities and locations of ionized meteor trails \cite<e.g.,>[and references therein]{reid-2024}. A single radar samples a limited region, while angular ambiguity and low-elevation uncertainty can place otherwise usable echoes in the wrong location. Multistatic links increase viewing-angle diversity and hence the number of Doppler measurements available for spatially resolved winds \cite<e.g.,>[]{stober+etal-2018,volz+etal-2021,urco+etal-2024}.

The SIMONe (Spread Spectrum Interferometric Multistatic Meteor Radar Observing Network) concept combines coded transmissions and interferometric arrays in a multistatic network \cite{chau+etal-2019}. Installations operate in Germany \cite{vierinen+etal-2019}, Argentina \cite{Conte2021FirstPatagonia}, Peru \cite{poblet+etal-2023b}, Norway \cite{huyghebaert+etal-2022a}, and, more recently, New Mexico \cite{obenberger+etal-2026} and Massachusetts \cite{vierinen+etal-2026b} in the USA.

We distinguish coherent and incoherent MIMO by how the measurements are combined. The radar literature also uses the term \emph{noncoherent MIMO} for processing that does not require relative phase information across channels \cite{godrich+etal-2008,he+blum-2009}. Even when each link is phase coherent, the scattered signals received over different links need not be mutually coherent \cite{derham+etal-2010}. In SIMONe, coherent MIMO uses transmitter and receiver phase differences from the \emph{same echo} to estimate its direction and location. Incoherent MIMO combines Doppler velocity estimates from different links to retrieve winds without using the relative phases across links. The links may observe different meteor trails at different times and ranges. Multistatic wind retrievals with single-transmitter links also combine Doppler velocity estimates in this way \cite<e.g.,>[]{stober+chau-2015,chau+etal-2017,spargo+etal-2019,zeng+etal-2024}.

\begin{figure}[!htbp]
    \centering
    \includegraphics[width=0.85\textwidth]{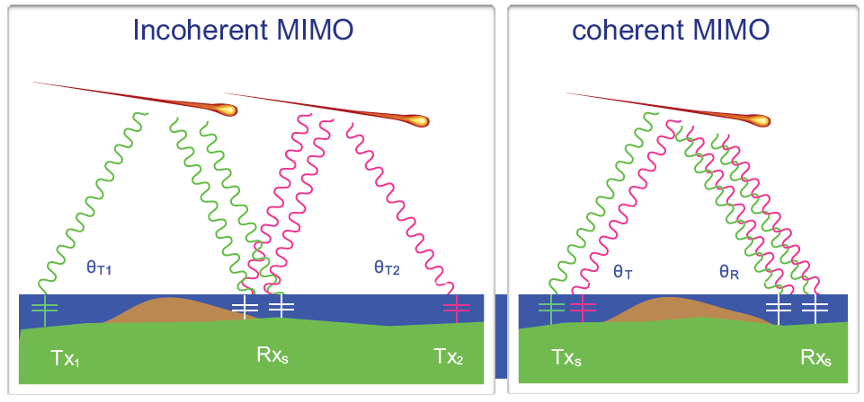}
    \caption{Schematic contrasting incoherent MIMO (left), in which two transmitters illuminate different meteor trails observed by a shared receiver array, with coherent MIMO (right), in which transmitter (Tx) and receiver (Rx) arrays observe the same meteor trail. Adapted from \protect\citeA{urco+etal-2019b}.}
    \label{fig:mimo}
\end{figure}

Figure~\ref{fig:mimo} illustrates these operations. In a far-field monostatic system, the transmitter and receiver view the target in the same direction. Separating the transmitted waveforms yields one virtual channel per transmitter--receiver element pair. Its phase depends on the sum of the two element positions, so shifting the transmitter shifts the virtual receiver array. If the shifts extend the aperture, the main lobe narrows and angular resolution can improve \cite<e.g.,>[Figure 3]{urco+etal-2018}. In the multistatic coherent link studied here, the arrays view the same echo from different directions. The measured bistatic range ties both views to one location. The question investigated in this paper is whether coupling the two views increases the usable geolocated coverage relative to transmitter-only MISO and receiver-only SIMO.

We demonstrate these implementations with ionized plasma trails generated during the uncontrolled hypersonic re-entry of a Falcon~9 upper stage \cite{wing+etal-2026,vierinen+etal-2026} and with specular-meteor detections used for wind estimation, both over northern Germany. SMR systems are not limited to purely specular meteor echoes: related interferometric and coherent-radar configurations have observed polar mesospheric summer echoes, non-specular meteor trails, auroral irregularities, and sporadic-E structures \cite<e.g.,>[]{younger+etal-2021,chau+stmaurice-2016,vierinen+etal-2022,sun+etal-2023}. Meteor radars can also detect objects in low Earth orbit \cite{kam+etal-2026}. In SIMONe, pseudo-random codes allow spatially separated transmitter arrays to operate simultaneously while their signals are separated in processing \cite{huyghebaert+etal-2022a}.

The implementations are demonstrated primarily with SIMONe Germany observations. The coherent estimators can be applied where both arrays provide calibrated phase measurements, while SCSC can be applied to other links with sparse echoes in range and Doppler frequency.

Section~\ref{sec:geometry} introduces coherent MIMO geometry; Section~\ref{sec:coherent} compares the four location estimators; Section~\ref{sec:incoherent} presents multi-transmitter decoding and SCSC. Sections~\ref{sec:discussion} and \ref{sec:conclusions} discuss the implications and summarize the findings.

\section{Coherent MIMO Geometry}
\label{sec:geometry}

Following \citeA{chau+etal-2019}, consider a far-field target illuminated by transmitter elements $p$ and $q$ and observed by receiver elements $m$ and $n$. The complex spatial coherence between the corresponding virtual channels is
\begin{equation}
\gamma_{mnpq} \propto \exp\!\left[-j\mathbf{k}_{\mathrm{R}}^{\top}\Delta\mathbf{r}_{mn}
-j\mathbf{k}_{\mathrm{T}}^{\top}\Delta\mathbf{r}_{pq}
+j\Delta\varphi_{\mathrm{R}mn}+j\Delta\varphi_{\mathrm{T}pq}\right]
\label{eq:MIMO}
\end{equation}
where $\mathbf{k}_{\mathrm{T}}$ and $\mathbf{k}_{\mathrm{R}}$ point from their respective sites toward the target. The superscript $\top$ denotes the transpose. The subscripts $\mathrm{T}$ and $\mathrm{R}$ denote quantities referenced to the transmitter and receiver, respectively. The vectors $\Delta\mathbf{r}_{pq}=\mathbf{r}_p-\mathbf{r}_q$ and $\Delta\mathbf{r}_{mn}=\mathbf{r}_m-\mathbf{r}_n$ are the transmitter and receiver baselines, and $\Delta\varphi_{\mathrm{T}pq}$ and $\Delta\varphi_{\mathrm{R}mn}$ are their instrumental phase differences. In local east--north--up coordinates at site $s\in\{\mathrm{T},\mathrm{R}\}$, let $\theta_s$ be elevation and $\phi_s$ azimuth measured clockwise from north. Then
\begin{eqnarray}
  \mathbf{k}_{\mathrm{T}} &=& k [\cos\theta_{\mathrm{T}}\sin\phi_{\mathrm{T}},\,\cos\theta_{\mathrm{T}}\cos\phi_{\mathrm{T}},\,\sin\theta_{\mathrm{T}}]^{\top} \label{eq:aod} \\
  \mathbf{k}_{\mathrm{R}} &=& k [\cos\theta_{\mathrm{R}}\sin\phi_{\mathrm{R}},\,\cos\theta_{\mathrm{R}}\cos\phi_{\mathrm{R}},\,\sin\theta_{\mathrm{R}}]^{\top}. \label{eq:aoa}
\end{eqnarray}
where $k=2\pi/\lambda$ and $\lambda$ is the radar wavelength. Equation~\ref{eq:MIMO} contains both angle-of-departure (AOD) and angle-of-arrival (AOA) phase terms. MISO retains only the transmitter term, SIMO retains only the receiver term, and coherent MIMO uses both.

Coherent MIMO should produce one physical target location from the joint AOD and AOA information. We consider two formulations. Independent MIMO estimates AOD and AOA separately from phase, then uses bistatic range for consistency testing and geolocation; this is analogous to two-stage localization in distributed radar \cite{haimovich+etal-2008}. Coupled MIMO includes the measured bistatic range during the angular search, restricting each trial AOD--AOA pair to a common point on the bistatic-range spheroid \cite{willis-2005}. This joint formulation is conceptually related to direct position determination \cite<e.g.,>[]{weiss-2004,bar-shalom+weiss-2011}. The algorithms used for these four modes are described in Section~\ref{sec:processing}; their observed differences are evaluated in Sections~\ref{sec:coherent} and~\ref{sec:discussion}.

\section{Coherent MIMO Improvements}
\label{sec:coherent}

The coherent MIMO prototype introduced by \citeA{chau+etal-2019} demonstrated the transmitter-side MISO (AOD) and receiver-side SIMO (AOA) solutions separately. Here we extend that work by estimating a single target position with independent and coupled MIMO processing and demonstrate both formulations with SIMONe Germany observations.

\begin{figure}[!htbp]
    \centering
    \includegraphics[width=\textwidth]{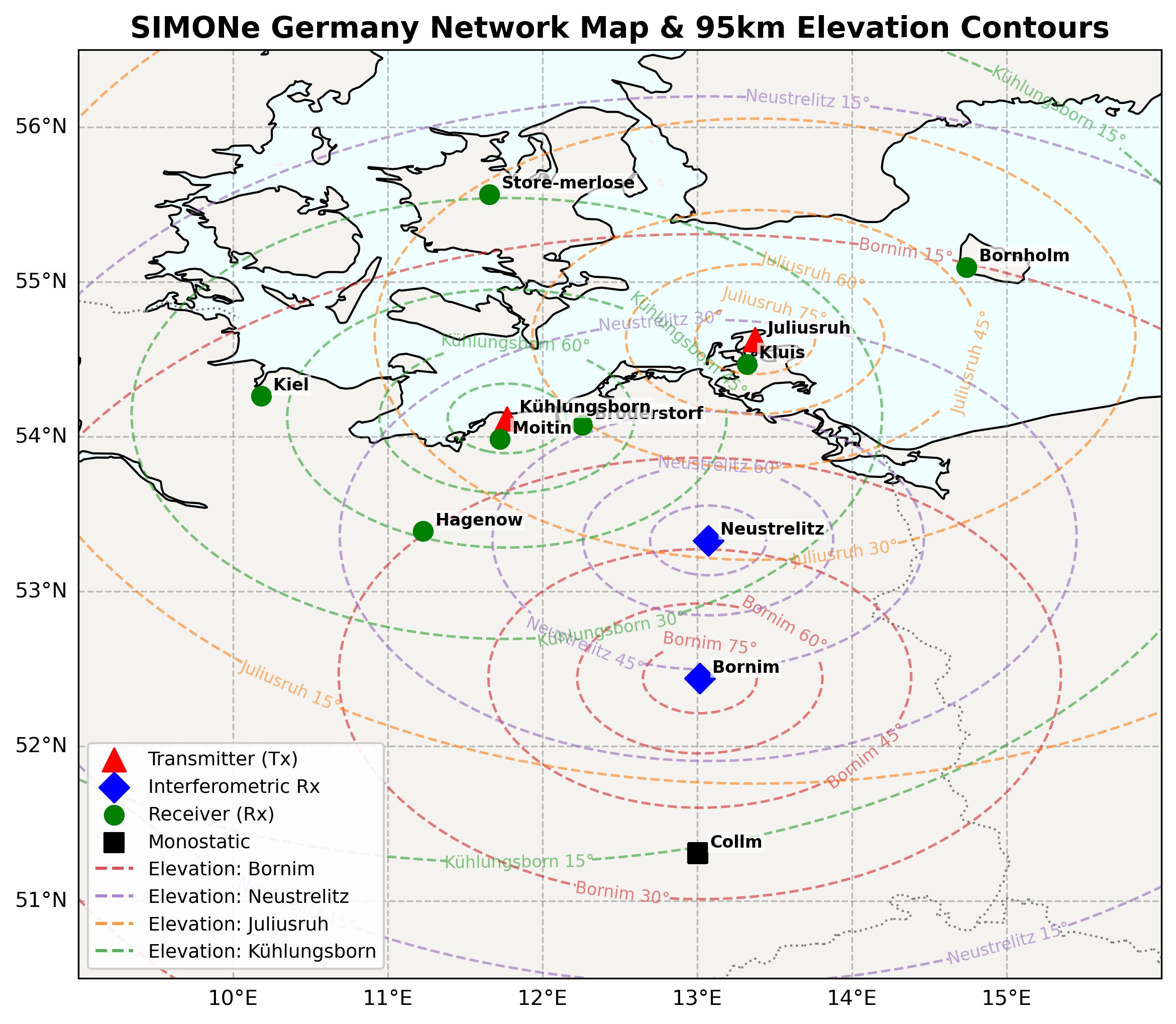}
    \caption{SIMONe Germany radar network as of July 2026. Red triangles denote six-element interferometric transmitters, blue diamonds denote five-element interferometric receivers, green circles denote single-antenna receivers, and the black square marks the Collm pulsed monostatic radar, which is not used in this study. Contours show the elevation angle of a target at 95-km altitude as viewed from each interferometric site.}
    \label{fig:simone_germany}
\end{figure}

Figure~\ref{fig:simone_germany} shows the SIMONe Germany network as of July 2026, including interferometric transmitters, interferometric receivers, and single-antenna receivers. The elevation contours emphasize that the same geographic location is generally observed at different elevation angles from the transmitter and receiver sites, an important distinction when comparing AOD- and AOA-based solutions. The Collm pulsed monostatic radar is also shown but is not used in this study.

Table~\ref{tab:simone-sites} lists the six sites used for the Falcon~9 observations. Each transmitter uses six pseudorandom binary phase codes, one per antenna. We select seeds to limit cross-correlation sidelobes among the 12 codes, including those from different sites \cite{urco+etal-2019b}. The seeds are 5, 20, 608, 1686, 2755 and 4972 for Kühlungsborn and 7, 14, 137, 220, 419 and 1796 for Juliusruh. Each code has 1,000 chips of $10\,\mu\mathrm{s}$ each and repeats every 10~ms.

We applied the iterative multi-transmitter decoder in Section~\ref{sec:decoder} to both the January 2023 meteor observations and the February 2025 Falcon~9 observations. For specular meteor trails, we separated the codes without compensating for Doppler phase rotation within a code period. Sampling the decoded signal once per period gives a 100-Hz sampling rate and a Nyquist interval of $\pm50$~Hz. This interval describes aliasing between successive periods. The Doppler shifts expected from wind-driven specular trails fall within this interval. Phase rotation during a code can still reduce the matched-filter response and leave residual sidelobes in other channels. For Falcon~9, we therefore searched over Doppler shifts during code separation using a range--Doppler matched-filter bank \cite{vierinen+etal-2026}. The observed trail echoes fell within $\pm50$~Hz. Doppler compensation is also relevant to fast targets such as meteor head echoes and to auroral scatter \cite{obenberger+etal-2026,huyghebaert+etal-2022a}.

\begin{table}[htbp]
\centering
\caption{SIMONe Germany sites used on 19 February 2025}
\label{tab:simone-sites}
\small
\begin{tabular}{@{}lrrll@{}}
\toprule
Site & Lat. ($^\circ$N) & Lon. ($^\circ$E) & Role & Antennas \\
\midrule
Kühlungsborn & 54.118 & 11.770 & Tx & 6 (pentagon and center) \\
Juliusruh    & 54.630 & 13.374 & Tx & 6 (pentagon and center) \\
Bornim       & 52.438 & 13.017 & Rx & 5 (Jones array) \\
Bornholm     & 55.095 & 14.742 & Rx & 1 \\
Hagenow      & 53.389 & 11.229 & Rx & 1 \\
Moitin       & 53.983 & 11.725 & Rx & 1 \\
\bottomrule
\end{tabular}
\par\smallskip
\begin{minipage}{0.96\linewidth}
\small
\textit{Note.} Each transmitter (Tx) operated at 32.55~MHz with a distinct 1,000-chip binary phase code per antenna (500~W, $10\,\mu\mathrm{s}$ per chip, 10~ms per code). Each receiver (Rx) recorded signals from both transmitters \cite{vierinen+etal-2026}.
\end{minipage}
\end{table}

\begin{figure}[!htbp]
    \centering
    \includegraphics[width=\textwidth]{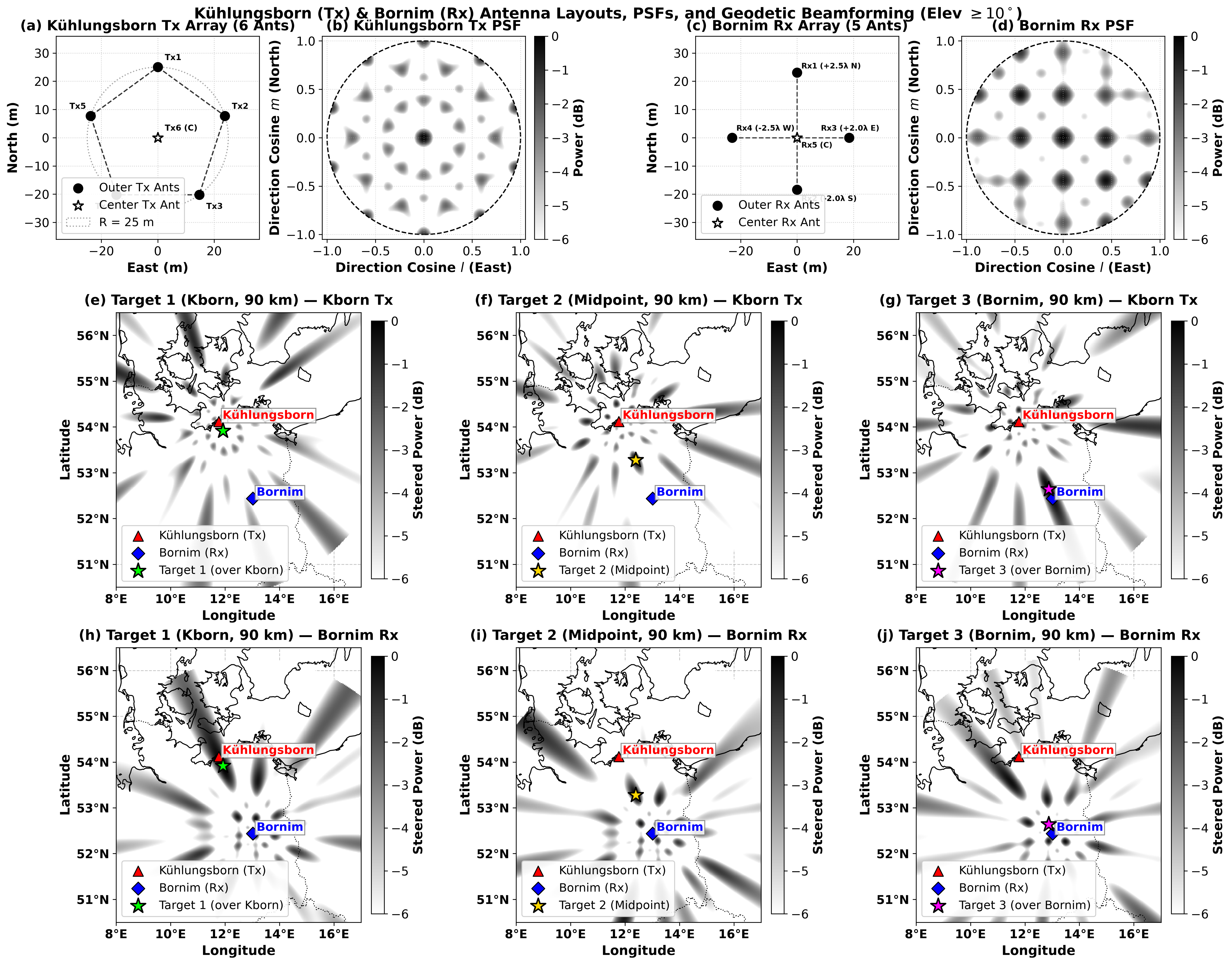}
    \caption{Antenna layouts, point-spread functions (PSFs), and geodetic beam patterns for the Kühlungsborn transmitter and Bornim receiver. (a) Six-element pentagon-plus-center transmitter array and (b) its transmitter-local PSF. (c) Five-element Jones receiver array and (d) its receiver-local PSF. The dashed circles delimit the upper hemisphere in east and north direction-cosine coordinates. (e--g) Kühlungsborn transmitter beam patterns and (h--j) Bornim receiver beam patterns for synthetic targets at 90-km altitude above Kühlungsborn, the link midpoint, and Bornim, respectively. The multiple high sidelobes and their changing geodetic footprints motivate coupling the two arrays through the measured bistatic range. Power is displayed relative to the peak on a common scale from $-6$ to $0$~dB.}
    \label{fig:configurations}
\end{figure}

Figure~\ref{fig:configurations} relates the physical arrays to their angular and geodetic point-spread functions (PSFs). In principle, three noncollinear elements with a spacing of less than or equal to half a wavelength are sufficient for unambiguous all-sky direction finding. Practical meteor-radar arrays use more elements and wider spacings to reduce mutual coupling and improve precision, at the expense of high sidelobes \cite{younger+etal-2013}. Because the Kühlungsborn pentagon-plus-center transmitter and Bornim Jones receiver \cite{Jones1998AnRadars} have different baseline geometries, their high sidelobes would occur at different direction cosines even if the arrays were co-located. Their geodetic footprints also depend strongly on target location: as elevation decreases, the projected aperture becomes smaller and the main lobe broadens. A sidelobe maximum in one array can correspond to a weak response in the other. Coupled MIMO evaluates both responses at the same candidate position on the measured range surface. A false maximum supported by only one array can therefore yield a larger residual in the joint fit.

\subsection{MIMO, MISO, and SIMO Processing for SIMONe Germany}
\label{sec:processing}

We process the same virtual-channel covariance data in four ways to isolate the information contributed by each array and by the bistatic-range constraint. SIMO and MISO provide receiver-only and transmitter-only baselines, respectively. Independent MIMO combines both phase solutions without range in the angular fit, whereas coupled MIMO imposes a common geodetic location during both beam search and refinement. A nonlinear least-squares (NLLS) refinement is enabled after the grid search in all four modes for the results presented here. All modes share the preprocessing and coordinate definitions below.

\subsubsection{Common signal processing}

The coherent MIMO examples presented here use data from the Kühlungsborn–Bornim and Juliusruh–Bornim multistatic links. Each transmitter has $N_{\mathrm{T}}=6$ antenna elements and the receiver has $N_{\mathrm{R}}=5$ antenna elements, producing
$N_{\mathrm{v}}=N_{\mathrm{T}}N_{\mathrm{R}}=30$ virtual MIMO channels for each link. The radar wavelength is $9.2102\,\mathrm{m}$.
At each receiver element $r$, the measured complex voltage contains delayed copies of the transmitted codes. Decoding separates these contributions by code and delay (Figure~\ref{fig:multi-tx-decoding}). For one link and one range gate, let $x_{r,t}[h]$ be the resulting complex amplitude for transmitter element $t$ at snapshot $h$. Stacking the six amplitudes for each of the five receiver elements gives the 30 entries of $\mathbf{x}[h]$.

For each fixed range gate and time interval, let $\mathbf{x}[h]\in\mathbb{C}^{N_{\mathrm{v}}}$ contain the simultaneous complex samples from all virtual channels in snapshot $h$. In frequency-domain processing, its entries are the corresponding Fourier coefficients at a fixed frequency bin. The virtual-array sample covariance matrix is then formed in time (zero-lag correlation) or frequency (cross-spectra) as
\begin{equation}
  \mathbf{R}
  = \frac{1}{N_s}\sum_{h=1}^{N_s}
    \mathbf{x}[h]\mathbf{x}^{H}[h],
\end{equation}
where the virtual-channel ordering is receiver first and transmitter second,
$i=(r-1)N_{\mathrm{T}}+t$ for one-based indices, $H$ is the Hermitian transpose, and $N_s$ is the number of snapshots in the average. Differences in channel gain are reduced by converting
$\mathbf{R}$ to a complex coherence matrix,
\begin{equation}
  \widetilde{\mathbf{R}}
  = \mathbf{D}^{-1/2}\mathbf{R}\mathbf{D}^{-1/2},
  \qquad
  \mathbf{D}=\operatorname{diag}(\mathbf{R}).
\end{equation}
The independent MIMO estimator below uses the dominant eigenvalue $\lambda_1$
and eigenvector $\mathbf{e}_1$ of $\widetilde{\mathbf{R}}$ for its initial
direction search. The coupled MIMO estimator instead searches the direction-cosine
grid using a complex least-squares fit to the measured coherences.
The MISO and SIMO estimators reduce the virtual covariance matrix to
the covariance of the relevant physical array, i.e., transmitter array for AOD or receiving array for AOA. All four modes use a
$256\times256$ direction-cosine grid over the upper local hemisphere. Throughout this paper, the local direction at site $s\in\{\mathrm{T},\mathrm{R}\}$ is
\begin{equation}
  \mathbf{u}_{s}=(\ell_s,m_s,n_s)^{\top},
  \qquad n_s=\sqrt{1-\ell_s^2-m_s^2}=\sin\theta_s,
  \qquad \ell_s^2+m_s^2\leq 1,
\end{equation}
where $\ell_s$, $m_s$, and $n_s$ are the east, north, and upward direction cosines, respectively, and $\theta_s$ is elevation angle. For azimuth $\phi_s$ measured clockwise from north, $\ell_s=\cos\theta_s\sin\phi_s$ and $m_s=\cos\theta_s\cos\phi_s$.
Adjacent range gates are separated by $3\,\mathrm{km}$ in total propagation path length. 

\subsubsection{Coupled MIMO}
Coupled MIMO uses both the measured phases and the measured bistatic range.
The transmitter is used as the reference site.  Let $\mathbf{p}_{\mathrm{T}}$
and $\mathbf{p}_{\mathrm{R}}$ be the transmitter and receiver positions in
Earth-centered, Earth-fixed (ECEF) coordinates, and define
\begin{equation}
  \mathbf{B}=\mathbf{p}_{\mathrm{R}}-\mathbf{p}_{\mathrm{T}}.
\end{equation}
For every trial direction $\mathbf{u}_{\mathrm{T}}$ on the transmitter-local
ENU grid, the direction is rotated into ECEF coordinates.  Given the measured
total bistatic path length $\rho$, the distance from the transmitter to the
candidate scattering point is
\begin{equation}
  d_{\mathrm{T}}
  = \frac{\rho^2-\lVert\mathbf{B}\rVert^2}
  {2\left(\rho-\mathbf{u}_{\mathrm{T}}^{\top}\mathbf{B}\right)}.
\end{equation}
The common ECEF scattering position and the corresponding receiver direction
are then
\begin{align}
  \mathbf{p} &= \mathbf{p}_{\mathrm{T}}
                 +d_{\mathrm{T}}\mathbf{u}_{\mathrm{T}},\\
  \mathbf{u}_{\mathrm{R}}
    &=\frac{\mathbf{p}-\mathbf{p}_{\mathrm{R}}}
    {\lVert\mathbf{p}-\mathbf{p}_{\mathrm{R}}\rVert}.
\end{align}
The receiver direction is rotated from ECEF to the receiver-local ENU frame.
Thus, the transmitter and receiver steering vectors always refer to one
physical point in a common coordinate system.

For element coordinates $\mathbf{r}_{\mathrm{T},t}$ and
$\mathbf{r}_{\mathrm{R},r}$ relative to their array phase centers, the steering vectors are
\begin{align}
  a_{\mathrm{T},t}(\mathbf{u}_{\mathrm{T}})
    &=\exp\!\left(jk\mathbf{r}_{\mathrm{T},t}^{\top}
                         \mathbf{u}_{\mathrm{T}}\right),\\
  a_{\mathrm{R},r}(\mathbf{u}_{\mathrm{R}})
    &=\exp\!\left(jk\mathbf{r}_{\mathrm{R},r}^{\top}
                         \mathbf{u}_{\mathrm{R}}\right),
\end{align}
where $t$ and $r$ index transmitter and receiver elements, respectively. The steering vectors $\mathbf{a}_{\mathrm{T}}$ and $\mathbf{a}_{\mathrm{R}}$ collect the corresponding entries in element order.

With the channel ordering defined above, the coupled virtual steering vector and its individual elements are
\begin{align}
  \mathbf{a}_{\mathrm{c}}
    &=\mathbf{a}_{\mathrm{R}}\otimes\mathbf{a}_{\mathrm{T}},\qquad
    a_{\mathrm{c},i}=a_{\mathrm{R},r}\,a_{\mathrm{T},t},\qquad
    i=(r-1)N_{\mathrm{T}}+t.
    \label{eq:steering}
\end{align}

For each grid direction, the corresponding model coherence between virtual
channels $i$ and $j$ is $a_{\mathrm{c},i}a_{\mathrm{c},j}^{*}$. A complex
amplitude $A$ is fitted to the off-diagonal coherences, and the direction with
the smallest least-squares residual supplies the initial estimate:

\begin{equation}
  (\widehat{\ell}_{\mathrm{T}},\widehat{m}_{\mathrm{T}})
  =\underset{\ell_{\mathrm{T}},m_{\mathrm{T}}}{\operatorname{argmin}}
  \;\underset{A\in\mathbb{C}}{\min}
  \sum_{i<j}\left|
    \widetilde{R}_{ij}
    -A a_{\mathrm{c},i}(\ell_{\mathrm{T}},m_{\mathrm{T}};\rho)
       a_{\mathrm{c},j}^{*}(\ell_{\mathrm{T}},m_{\mathrm{T}};\rho)
  \right|^2.
\end{equation}

When NLLS refinement is enabled, this same
complex-coherence objective is minimized continuously over the reference-site
direction and $A$, with the measured range held fixed. At every NLLS iteration,
the receiver direction is recomputed from the same
ECEF scattering position and the measured range.  Consequently, both the grid
search and its NLLS refinement obey the same bistatic range constraint. NLLS
refines the reported direction, while the grid-derived detection statistic is
retained for the signal-to-noise ratio (SNR) calculation.

\subsubsection{Independent MIMO}

Independent MIMO estimates the transmitter angle of departure and receiver angle of arrival
from phase information without using range in the angular estimator.  The
dominant virtual-array eigenvector is reshaped as an
$N_{\mathrm{R}}\times N_{\mathrm{T}}$ matrix and factorized using a singular
value decomposition,
\begin{equation}
  \operatorname{reshape}(\mathbf{e}_1)
  =\mathbf{U}\mathbf{\Sigma}\mathbf{V}^{H}.
\end{equation}
The first left and right singular components provide separate receiver and
transmitter phase signatures, denoted by
$\widehat{\mathbf{a}}_{\mathrm{R}}$ and
$\widehat{\mathbf{a}}_{\mathrm{T}}$.  Two independent local beam patterns are
then evaluated:
\begin{align}
  B_{\mathrm{T}}(\ell_{\mathrm{T}},m_{\mathrm{T}})
    &=\left|\mathbf{a}_{\mathrm{T}}^{H}
                    \widehat{\mathbf{a}}_{\mathrm{T}}\right|^2,\\
  B_{\mathrm{R}}(\ell_{\mathrm{R}},m_{\mathrm{R}})
    &=\left|\mathbf{a}_{\mathrm{R}}^{H}
                    \widehat{\mathbf{a}}_{\mathrm{R}}\right|^2.
\end{align}
Their maxima are selected separately in the two local ENU coordinate systems.
Although the calculation is repeated for every radar range sample, the range
does not enter either angular beam pattern.

When NLLS is enabled, two pairs of direction cosines (AOD and AOA) and a complex
amplitude are fitted to the off-diagonal complex coherences:
\begin{equation}
  \min_{\ell_{\mathrm{T}},m_{\mathrm{T}},\ell_{\mathrm{R}},m_{\mathrm{R}},A}
  \sum_{i<j}\left|
  \widetilde{R}_{ij}
  -A\exp\!\left\{jk\left[
    \Delta\mathbf{r}_{\mathrm{T},ij}^{\top}\mathbf{u}_{\mathrm{T}}
   +\Delta\mathbf{r}_{\mathrm{R},ij}^{\top}\mathbf{u}_{\mathrm{R}}
  \right]\right\}\right|^2.
\end{equation}
No range or station-position information appears in this NLLS objective, so
the transmitter and receiver directions remain independently estimated.

The independent spatial power is
\begin{equation}
  P_{\mathrm{i}}
  =\lambda_1 B_{\mathrm{T},\max}B_{\mathrm{R},\max}.
\end{equation}
As in coupled processing, NLLS changes the direction estimate
but not the grid-derived power used to calculate SNR.

After the range-independent direction solution has been obtained, the measured
range is used only for quality control and geolocation.  The transmitter
direction and measured bistatic range predict a receiver direction through the
ECEF geometry.  A detection is retained when the angular separation between
this predicted direction and the independently measured receiver direction is
at most $5^{\circ}$; this test can be disabled by setting the consistency
threshold to zero.  Accepted detections are finally geolocated using the
transmitter-referenced direction and the measured bistatic range.

\subsubsection{Single-array processing common to MISO and SIMO}

The MISO and SIMO modes use phase differences from only one of the two
antenna arrays.  They begin with the same normalized virtual covariance
$\widetilde{\mathbf{R}}$ used by the MIMO modes, but retain only virtual
covariance entries for which the element index at the other site is the same.
Those blocks are averaged to form a physical-array covariance matrix.

For MISO, the transmitter-array covariance is
\begin{equation}
  \overline{R}_{\mathrm{T},tt'}
  =\frac{1}{N_{\mathrm{R}}}
    \sum_{r=1}^{N_{\mathrm{R}}}
    \widetilde{R}_{(r,t),(r,t')},
\end{equation}
whereas for SIMO the receiver-array covariance is
\begin{equation}
  \overline{R}_{\mathrm{R},rr'}
  =\frac{1}{N_{\mathrm{T}}}
    \sum_{t=1}^{N_{\mathrm{T}}}
    \widetilde{R}_{(r,t),(r',t)}.
\end{equation}
Phase differences from the other physical array are therefore excluded:
MISO does not use receiver baselines, and SIMO does not use transmitter
baselines. Neither mode requires an absolute phase reference between the
transmitter and receiver sites. The reduced matrix is
again normalized by its diagonal,
\begin{equation}
  \mathbf{C}_{s}
  =\mathbf{D}_{s}^{-1/2}\overline{\mathbf{R}}_{s}
   \mathbf{D}_{s}^{-1/2},
  \qquad
  \mathbf{D}_{s}=\operatorname{diag}(\overline{\mathbf{R}}_{s}),
  \qquad s\in\{\mathrm{T},\mathrm{R}\}.
\end{equation}

Only the upper-triangular off-diagonal coherences $C_{s,ij}$ are passed to
the single-array peak search in the Bartlett beamformer.  If
$\Delta\mathbf{r}_{s,ij}=\mathbf{r}_{s,i}-\mathbf{r}_{s,j}$, its implemented
spatial score is
\begin{equation}
  P_s(\ell_s,m_s)
  =2\operatorname{Re}\!\left\{
    \sum_{i<j} C_{s,ij}
    \exp\!\left[-jk\Delta\mathbf{r}_{s,ij}^{\top}\mathbf{u}_s\right]
  \right\}.
\end{equation}
The largest grid value supplies the initial direction estimate.  When NLLS
is enabled, that estimate initializes the phase-only fit
\begin{equation}
  \min_{\ell_s,m_s,\alpha}
  \sum_{i<j}\left|
    C_{s,ij}-\alpha
    \exp\!\left(jk\Delta\mathbf{r}_{s,ij}^{\top}\mathbf{u}_s\right)
  \right|^2,
\end{equation}
where $\alpha$ is one complex coherence amplitude. The fit is constrained to
the upper hemisphere through $n_s=\sqrt{1-\ell_s^2-m_s^2}$. Neither the peak in the Bartlett beamformer
search nor this NLLS objective contains the measured range or the position of
the other site.

If NLLS succeeds, the weight used to scale the power is
$|\widehat{\alpha}|N_{\mathrm{ant}}$, where
$N_{\mathrm{ant}}=N_{\mathrm{T}}$ for MISO and
$N_{\mathrm{ant}}=N_{\mathrm{R}}$ for SIMO;
otherwise the grid-peak score is retained.  This
weight is multiplied by the average power for the same
range--time bin.  The initial processing mask remains common to all modes and
is determined from that power relative to its median noise estimate.

\subsubsection{MISO}

MISO processing uses the $N_{\mathrm{T}}=6$ Kühlungsborn (or Juliusruh) transmitter elements and
their $N_{\mathrm{T}}(N_{\mathrm{T}}-1)/2=15$ baselines.  Receiver channels
contribute through the average in
$\overline{\mathbf{R}}_{\mathrm{T}}$, but their relative phases and baselines
do not enter the direction estimate.  The output
$(\ell_{\mathrm{T}},m_{\mathrm{T}})$ is consequently a direction in the
transmitter-local ENU system.

The analysis applies the single-array grid search independently at
every measured range gate and time bin. The range label identifies which covariance sample
is processed, but it does not constrain the MISO angular solution. After the
direction has been estimated, the total bistatic path length and both site
positions are supplied to the same ECEF bistatic geolocation calculation used
by the MIMO products.  The transmitter is the reference site for this
conversion.

\subsubsection{SIMO}

SIMO processing uses the $N_{\mathrm{R}}=5$ Bornim receiver elements and
their $N_{\mathrm{R}}(N_{\mathrm{R}}-1)/2=10$ baselines.  Transmitter channels
contribute through the average in
$\overline{\mathbf{R}}_{\mathrm{R}}$, while transmitter-array phase
differences are discarded.  The estimated
$(\ell_{\mathrm{R}},m_{\mathrm{R}})$ is therefore expressed in the
receiver-local ENU system.

As in MISO, the angular solution is repeated for each range--time bin but is
independent of range.  Geolocation is performed afterward using the measured
total bistatic path length.  In the common geolocation routine, the site order
is reversed so that Bornim, the receiver, acts as the local directional
reference and Kühlungsborn is the remote site. This changes only the reference of
the reported direction; the physical bistatic path remains the same.

\begin{figure}[htbp]
  \centering
  \includegraphics[width=\textwidth]{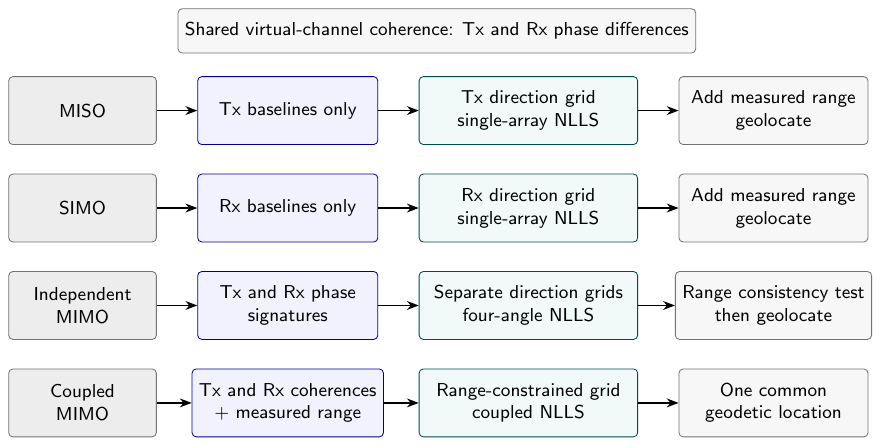}
  \caption{Processing paths used for the four direction-estimation modes. All start from the transmitter (Tx) and receiver (Rx) phase terms in Equation~\ref{eq:MIMO}, but MISO and SIMO retain only one array's baselines. Each mode applies nonlinear least-squares (NLLS) refinement after beamforming on a direction grid. Independent MIMO estimates two directions without range in the angular fit and applies range afterward for consistency testing and geolocation. Coupled MIMO uses the measured bistatic range in both the grid search and NLLS refinement to report one location.}
  \label{fig:mode-processing}
\end{figure}

\subsubsection{Principal distinction}

Figure~\ref{fig:mode-processing} summarizes where the measured range enters each processing path. In spectral processing, only frequency bins that pass the common detection mask enter the direction estimators. Each selected bin is processed independently to estimate its echo location and amplitude.

Before directional estimation, channel powers are integrated incoherently to form a common detection mask. This averaging reduces random noise fluctuations and improves the reliability of candidate selection without assuming a trial look direction. Direction-dependent coherent integration could provide additional sensitivity, but requires an all-sky search for every range--time sample; its computational implications are discussed in Section~\ref{sec:discussion}.

\subsection{Falcon~9 hypersonic re-entry event}

The four processing modes are first compared using the uncontrolled hypersonic re-entry of a Falcon~9 upper stage over northern Germany on 19 February 2025. During hypersonic atmospheric passage, shock heating and ablation generated sufficiently ionized trails to produce detectable radar backscatter. Coincident optical observations resolved multiple fragments, whereas SIMONe detected the persistent plasma trails behind them rather than the rapidly moving objects themselves \cite{vierinen+etal-2026}. The radar echoes followed the projected re-entry corridor but moved more slowly than the optical fragments, as expected for plasma left behind by the descending objects. Several radar trajectories are visible, consistent with different fragments crossing the multistatic links at altitudes separated by more than 10~km.

\begin{figure}[!htbp]
    \centering
    \includegraphics[width=\textwidth]{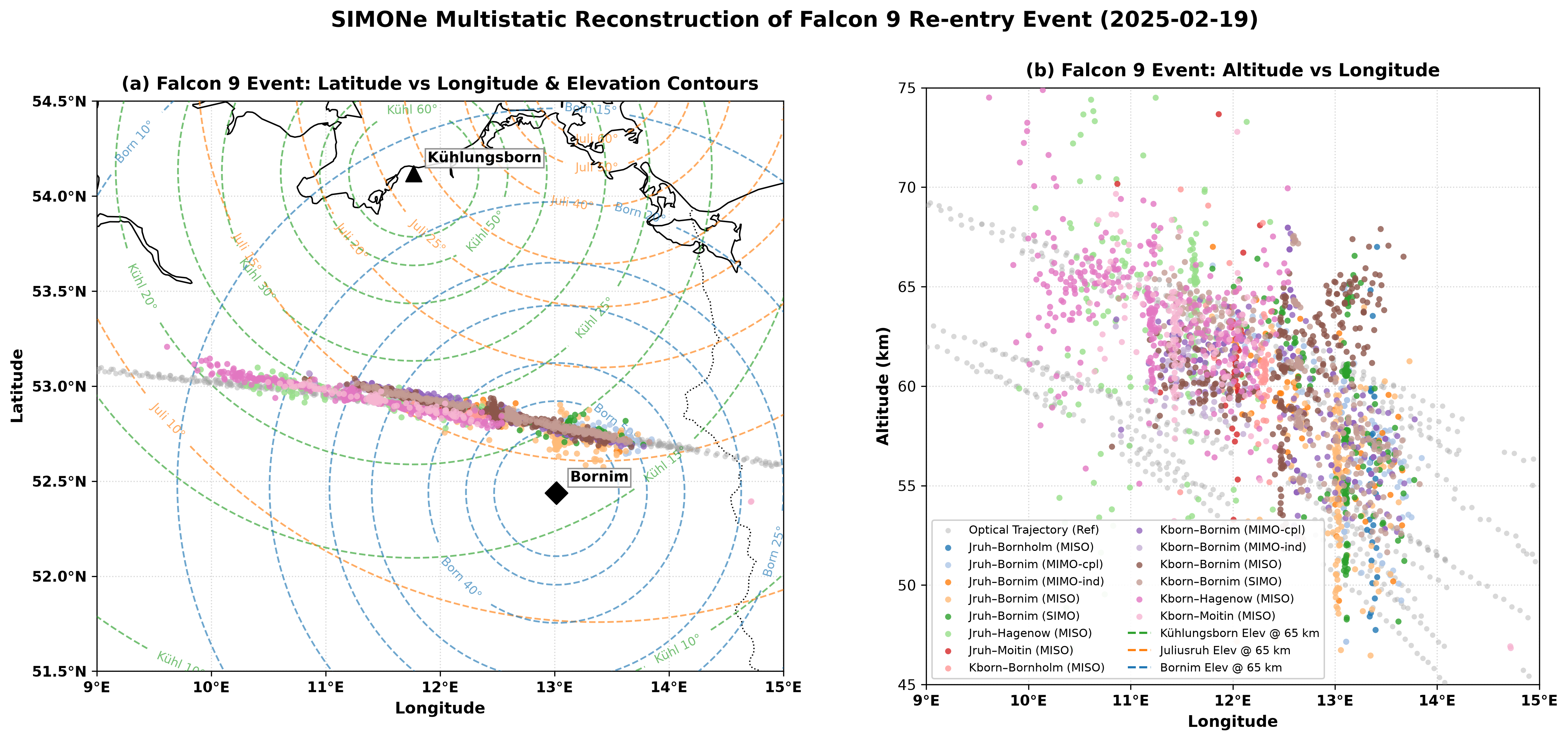}
    \caption{Multistatic reconstruction of echoes from ionized plasma trails generated during the hypersonic Falcon~9 re-entry on 19 February 2025. (a) Latitude--longitude locations from the available SIMONe links, overlaid with elevation-angle contours for the Kühlungsborn, Juliusruh, and Bornim interferometers. (b) Retrieved altitude versus longitude. Colors identify radar link and processing mode; gray points show the optical reference trajectories from \protect\citeA{vierinen+etal-2026}. The radar links sample different portions of a common ground track but span several altitude branches associated with distinct fragments or trails.}
    \label{fig:falcon}
\end{figure}

Figure~\ref{fig:falcon} combines detections from the available SIMONe links. Despite observing different portions of the trail and viewing them at different elevation angles, the links recover a common northwest–southeast trajectory that closely follows the optical reference in latitude and longitude. The radar detections are concentrated mainly near the upper optical trajectories, while the broad altitude spread indicates that different links and processing modes sampled different fragments or portions of their trails.

\begin{figure}[!htbp]
    \centering
    \includegraphics[width=\textwidth]{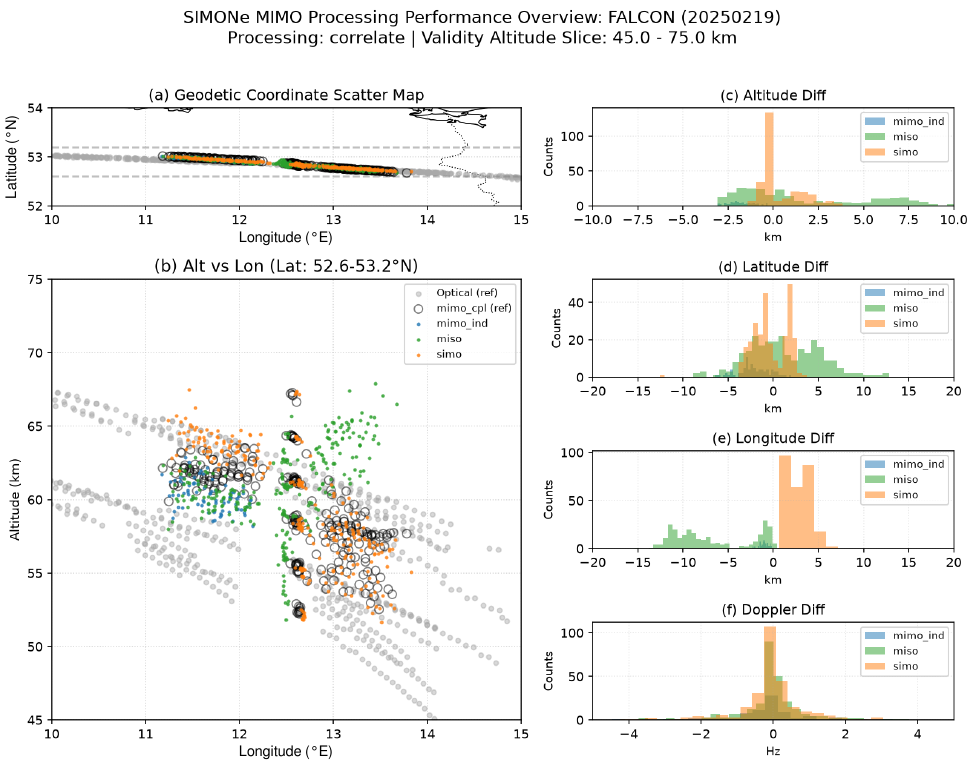}
    \caption{Comparison of direction-estimation modes for the Falcon~9 event on the Kühlungsborn--Bornim link, with coupled MIMO used as the reference. (a) Geodetic locations and (b) altitude versus longitude; gray points denote the optical trajectories and open circles denote coupled-MIMO locations. (c--f) Counts per bin for altitude, latitude, longitude, and Doppler-frequency differences for independent MIMO, MISO, and SIMO relative to coupled MIMO.}
    \label{fig:falcon_spatial}
\end{figure}

\begin{figure}[!htbp]
    \centering
    \includegraphics[width=\textwidth]{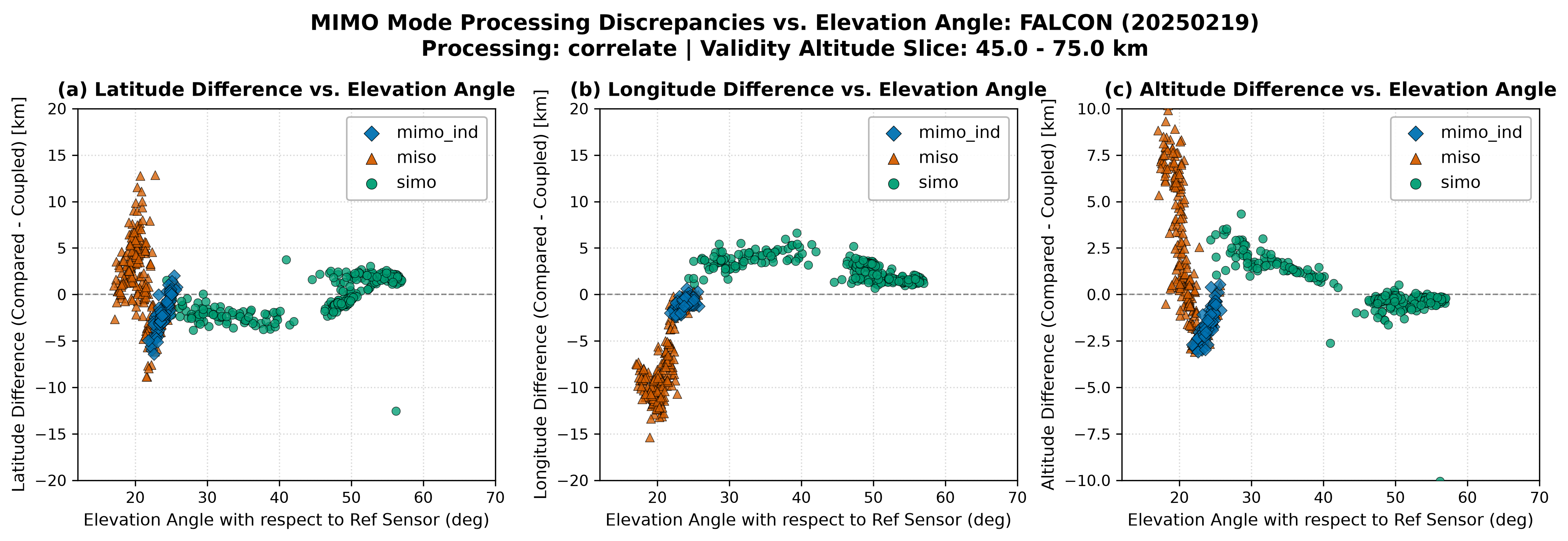}
    \caption{Geodetic discrepancies relative to coupled MIMO as a function of elevation angle at the directional reference site for the Falcon~9 event: (a) latitude, (b) longitude, and (c) altitude differences. Points show individual detections for independent MIMO, MISO, and SIMO. The pronounced low-elevation departures illustrate the nonlinear mapping of angular and calibration errors into position.}

    \label{fig:falcon_elevation}
\end{figure}

Figures~\ref{fig:falcon_spatial} and \ref{fig:falcon_elevation} compare independent MIMO, MISO, and SIMO against coupled MIMO for the Kühlungsborn--Bornim link. Independent MIMO generally remains within a few kilometers of the coupled solution but shows negative latitude and altitude offsets near the lowest elevation angles. SIMO agrees more closely because Bornim observes most of these echoes at relatively high elevation. MISO has broader, asymmetric discrepancies as the Kühlungsborn elevation decreases, including a secondary longitude-offset population near $-10$~km and altitude differences extending to approximately $+10$~km. In the later part of the track, the coupled altitudes follow the optical trajectories more closely than the MISO estimates, which rise above them (Figure~\ref{fig:falcon_spatial}b). Although both arrays are well calibrated over most of the sky, residual phase offsets can vary with elevation \cite{chau+etal-2019}. In addition, the effective projected aperture decreases and the PSF peak broadens toward low elevation, amplifying small angular errors when mapped into geodetic position. The spread in altitude near $12.6^\circ$E in Figure~\ref{fig:falcon_spatial}b could reflect multiple fragments, multipath propagation or imperfect decoding near closest approach, where returns exceeding the noise by more than 25~dB can generate spurious range responses \cite{urco+etal-2019b}. The observations do not distinguish these contributions.

The meteor and wind comparisons below use coupled MIMO as a common reference because it yields one range-constrained location from both arrays. Independent MIMO remains a diagnostic of the consistency between separately estimated AODs and AOAs.

\subsection{Specular meteor echoes and wind estimation}

\begin{figure}[!htbp]
    \centering
    \includegraphics[width=\textwidth]{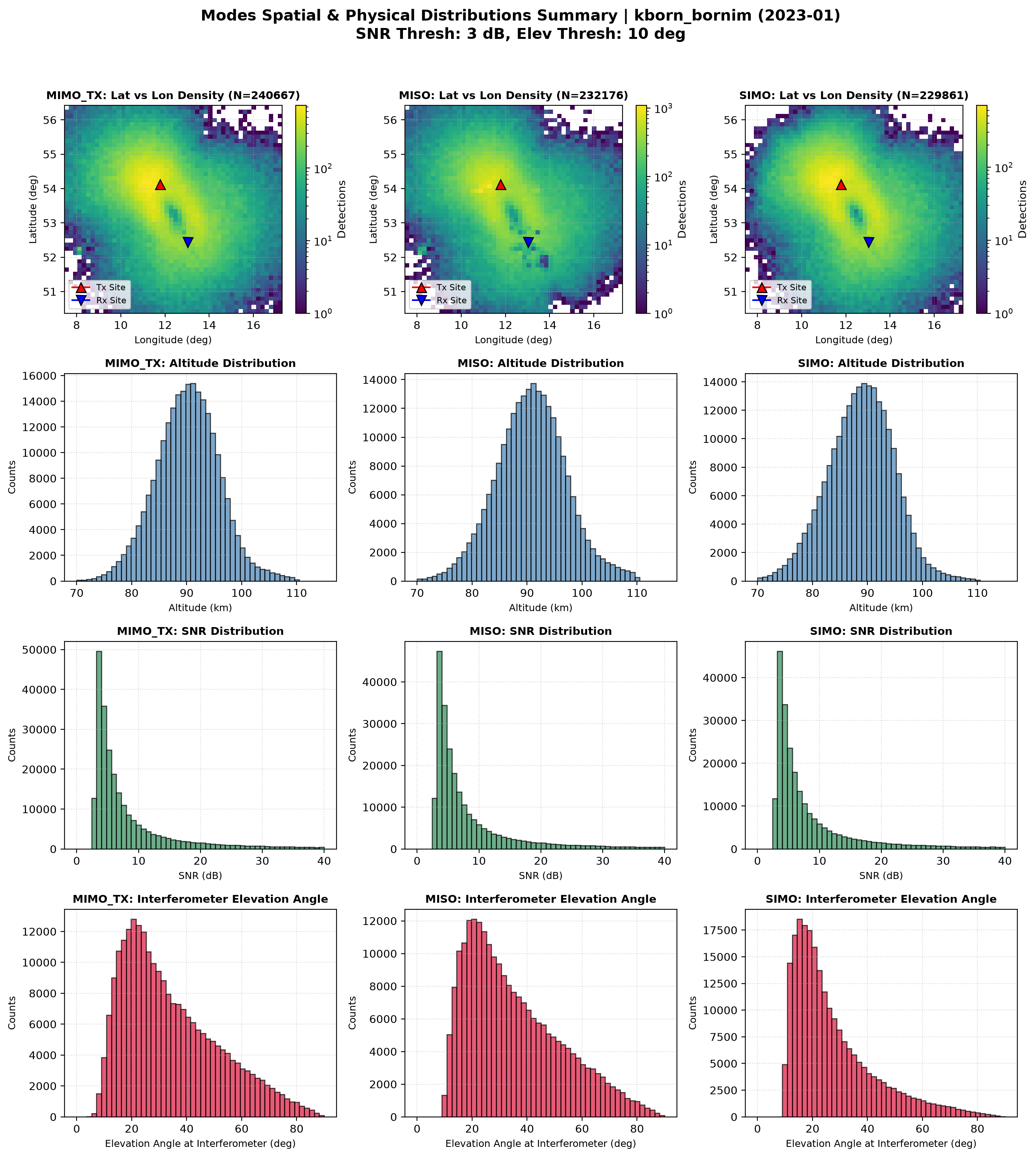}
    \caption{Spatial and physical distributions of January 2023 specular-meteor detections from the Kühlungsborn--Bornim link for coupled MIMO (left column), MISO (middle), and SIMO (right), using an SNR threshold of 3~dB and a minimum elevation of $10^\circ$, and a retrieved-altitude interval of 70--110~km. Rows show latitude--longitude detection density, altitude, SNR, and elevation-angle distributions. MIMO\_TX denotes coupled MIMO. Symbols mark the transmitter and receiver sites; $N$ gives the number of retained detections.}
    \label{fig:smr_distributions}
\end{figure}

We next compare three processing modes using specular meteor echoes observed by the Kühlungsborn--Bornim link during January 2023: coupled MIMO, MISO, and SIMO. Coupled MIMO is the reference solution. Locations are reported in geodetic coordinates; unless stated otherwise, local directions are referenced to the transmitter. Figure~\ref{fig:smr_distributions} summarizes the spatial coverage and the altitude, SNR, and elevation-angle distributions for a 3-dB SNR threshold, a $10^\circ$ minimum elevation, and retrieved altitudes of 70--110~km, consistent with expected meteor-ablation altitudes. Here, a retained detection is a candidate that passes the stated selection criteria after geolocation with the corresponding method. Coupled MIMO retains 240,667 detections, compared with 232,176 for MISO and 229,861 for SIMO, and produces the most spatially continuous coverage between and beyond the two sites. The maps show localized minima in detection density near and beyond Bornim, particularly for MISO. The elevation cutoff can exclude echoes seen at low elevation from Kühlungsborn. Ambiguous angular solutions can also shift detections out of particular map cells. Neither mechanism alone can be identified as the cause of the minima. The SIMO altitude distribution has a more pronounced low-altitude tail. The joint sensitivity of the transmitter beam and the receiver at low elevation could change the relative sampling of these altitudes.

\begin{figure}[!htbp]
    \centering
    \includegraphics[width=\textwidth]{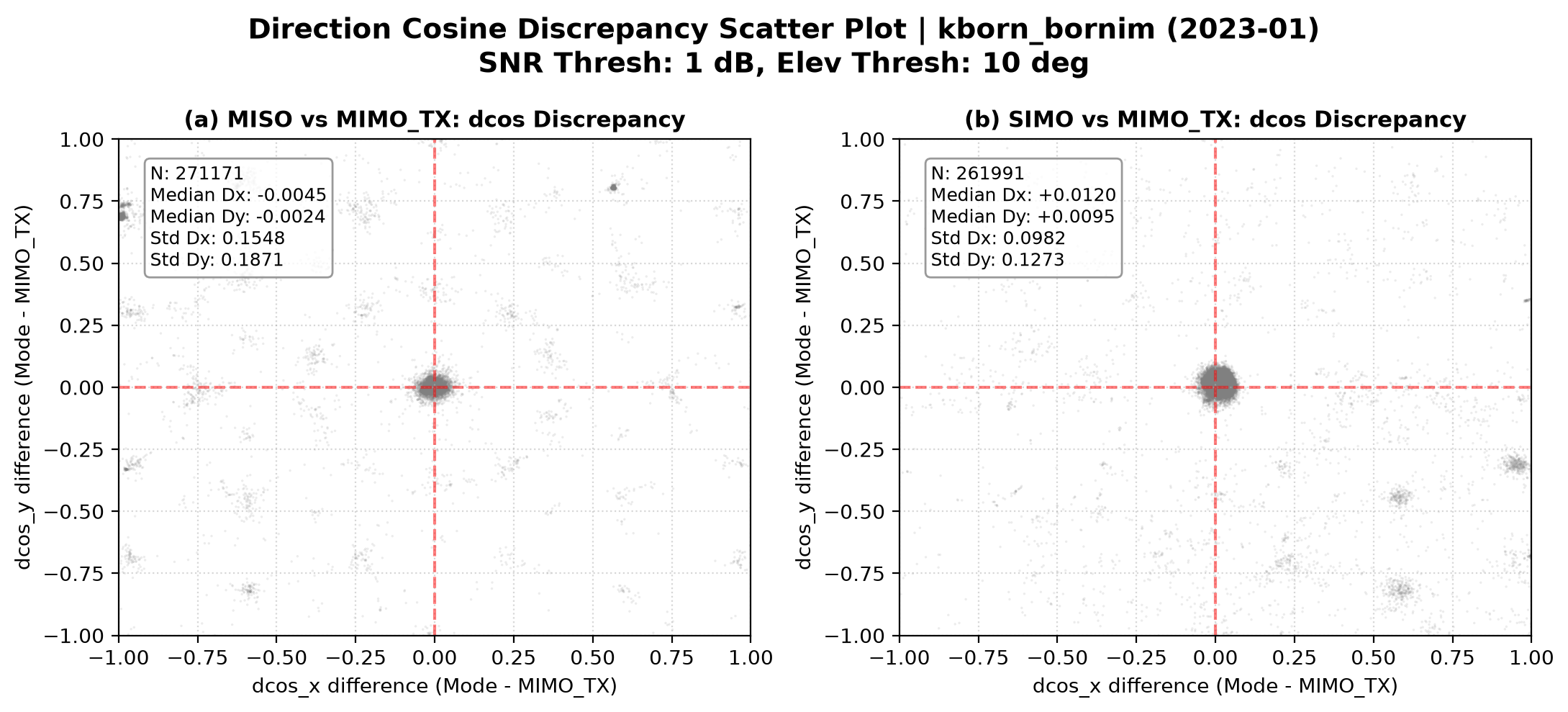}
    \caption{East and north direction-cosine differences for (a) MISO and (b) SIMO relative to coupled MIMO for the January 2023 Kühlungsborn--Bornim data set, using a 1-dB SNR threshold and a $10^\circ$ minimum elevation with no altitude filter. The different SNR and altitude selections account for the larger counts than in Figure~\ref{fig:smr_distributions}. Both are expressed in the transmitter-local frame. The figure labels dcos\_x and dcos\_y correspond to $\ell_{\mathrm{T}}$ and $m_{\mathrm{T}}$, respectively, and MIMO\_TX denotes coupled MIMO. Dashed lines mark zero difference; off-center populations are consistent with solutions mapped to different interferometer lobes.}
    \label{fig:dcos_differences}
\end{figure}

Figure~\ref{fig:dcos_differences} shows east and north direction-cosine differences relative to coupled MIMO at a 1-dB SNR threshold and $10^\circ$ minimum elevation, without an altitude filter. SIMO directions are converted to the transmitter-local frame before comparison. Approximately 96.8\% of MISO detections and 97.9\% of SIMO detections fall within the one-standard-deviation bounds for the direction-cosine differences relative to coupled MIMO. The faint clusters away from zero, for example near $(0.9,-0.3)$ in panel~b, resemble features of the single-array point-spread functions (Figure~\ref{fig:configurations}), consistent with alternative-lobe associations.

\begin{figure}[!htbp]
    \centering
    \includegraphics[width=\textwidth]{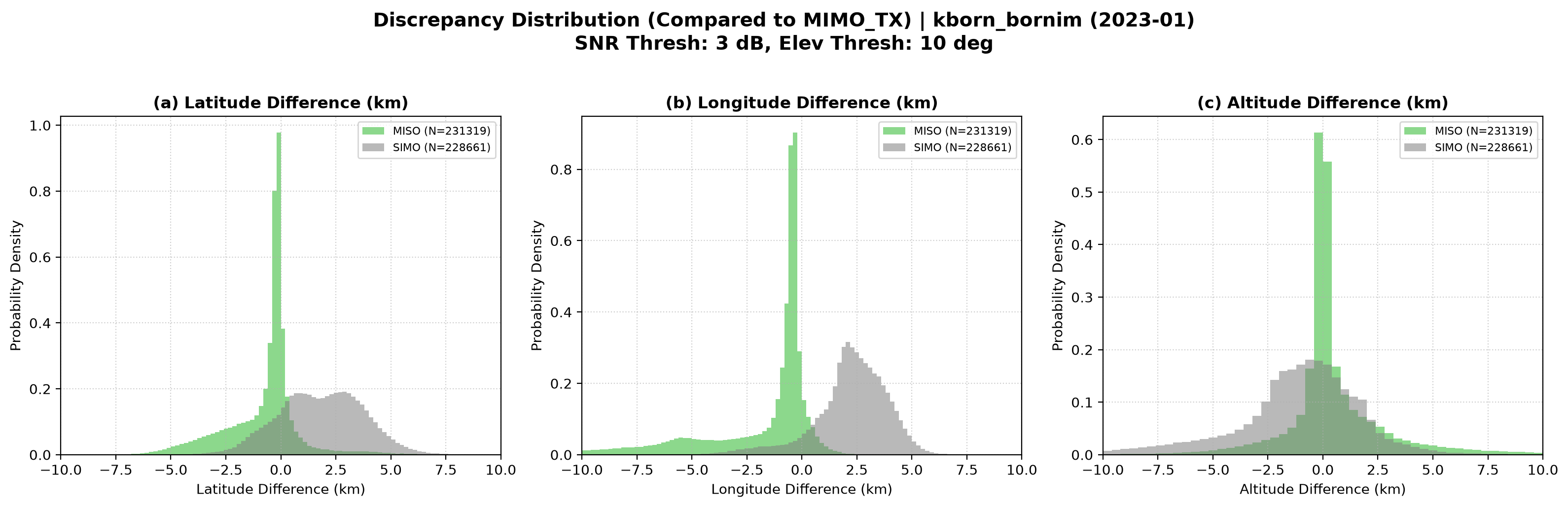}
    \caption{Probability-density distributions of (a) latitude, (b) longitude, and (c) altitude differences for MISO and SIMO relative to coupled MIMO. Positive values indicate that the single-array solution exceeds the coupled-MIMO coordinate. The same 3-dB SNR and $10^\circ$ elevation thresholds as in Figure~\ref{fig:smr_distributions} are applied.}
    \label{fig:spatial_differences}
\end{figure}

\begin{figure}[!htbp]
    \centering
    \includegraphics[width=.89\textwidth]{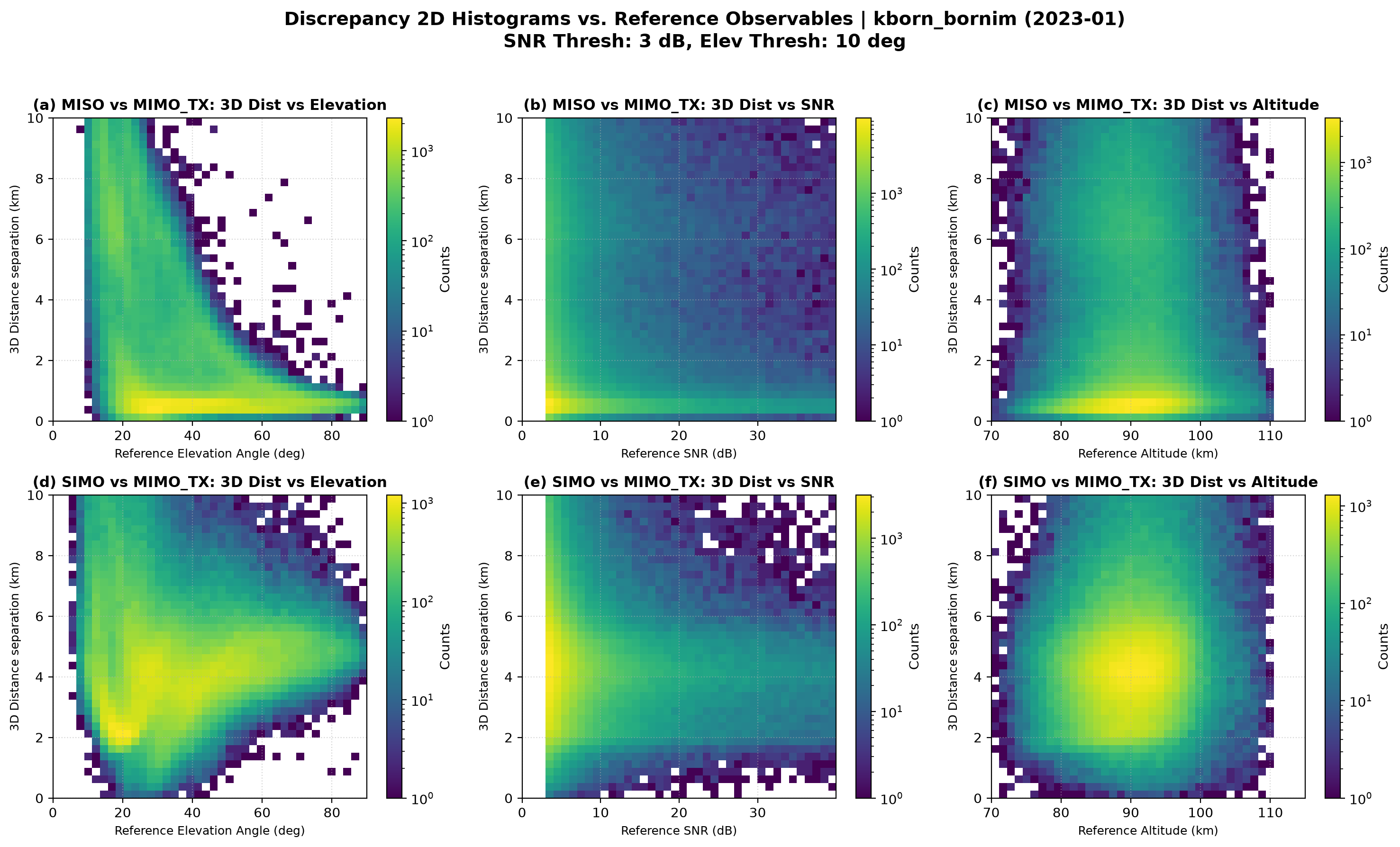}
    \caption{Three-dimensional separation between single-array and coupled-MIMO geolocations as a function of reference elevation angle (left), SNR (middle), and altitude (right). The upper row compares MISO with coupled MIMO and the lower row compares SIMO with coupled MIMO. Color denotes the number of detections in each bin.}
    \label{fig:dependence_differences}
\end{figure}

For the 3-dB comparison, Figure~\ref{fig:spatial_differences} shows position differences for paired detections. MISO differences cluster near zero with broad tails, while SIMO has horizontal offsets of a few kilometers and a broader altitude distribution. The largest three-dimensional separations occur at low elevation and low SNR (Figure~\ref{fig:dependence_differences}). SIMO also samples relatively more low-elevation directions than the transmitter-referenced modes (Figure~\ref{fig:smr_distributions}). The differences quantify agreement with coupled MIMO. Absolute position error requires an independent reference.

\begin{figure}[!htbp]
    \centering
    \includegraphics[width=.89\textwidth]{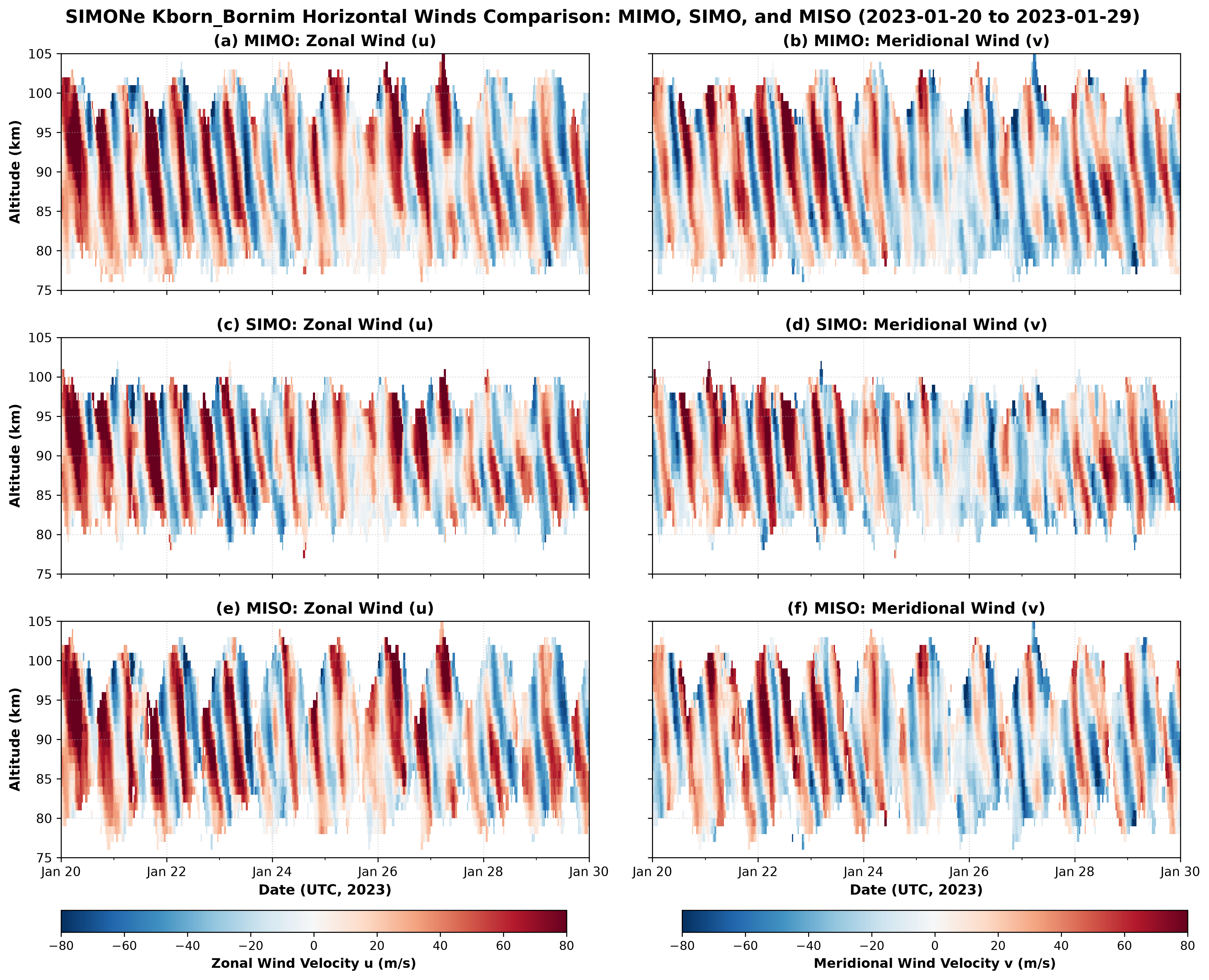}
    \caption{Time--altitude comparison of horizontal winds derived from coupled MIMO (top row), SIMO (middle), and MISO (bottom) for 20--29 January 2023. Left and right columns show zonal ($u$) and meridional ($v$) wind, respectively. All modes recover similar tidal structures, while coupled MIMO extends the usable altitude coverage.}
    \label{fig:mimo_winds}
\end{figure}

Figure~\ref{fig:mimo_winds} shows that all three modes recover similar tidal evolution during 20--29 January 2023, while coupled MIMO yields more continuous coverage, particularly above 98~km. Winds use two-dimensional Gaussian weighting with widths of 30~min and 1~km. A detection must exceed $30^\circ$ elevation at the interferometer supplying its angular estimate; coupled MIMO requires this at both sites. Thus, the wind samples differ in both geolocation and selection, and the coverage change cannot be attributed solely to improved angular estimation.

\begin{figure}[!htbp]
    \centering
    \includegraphics[width=\textwidth]{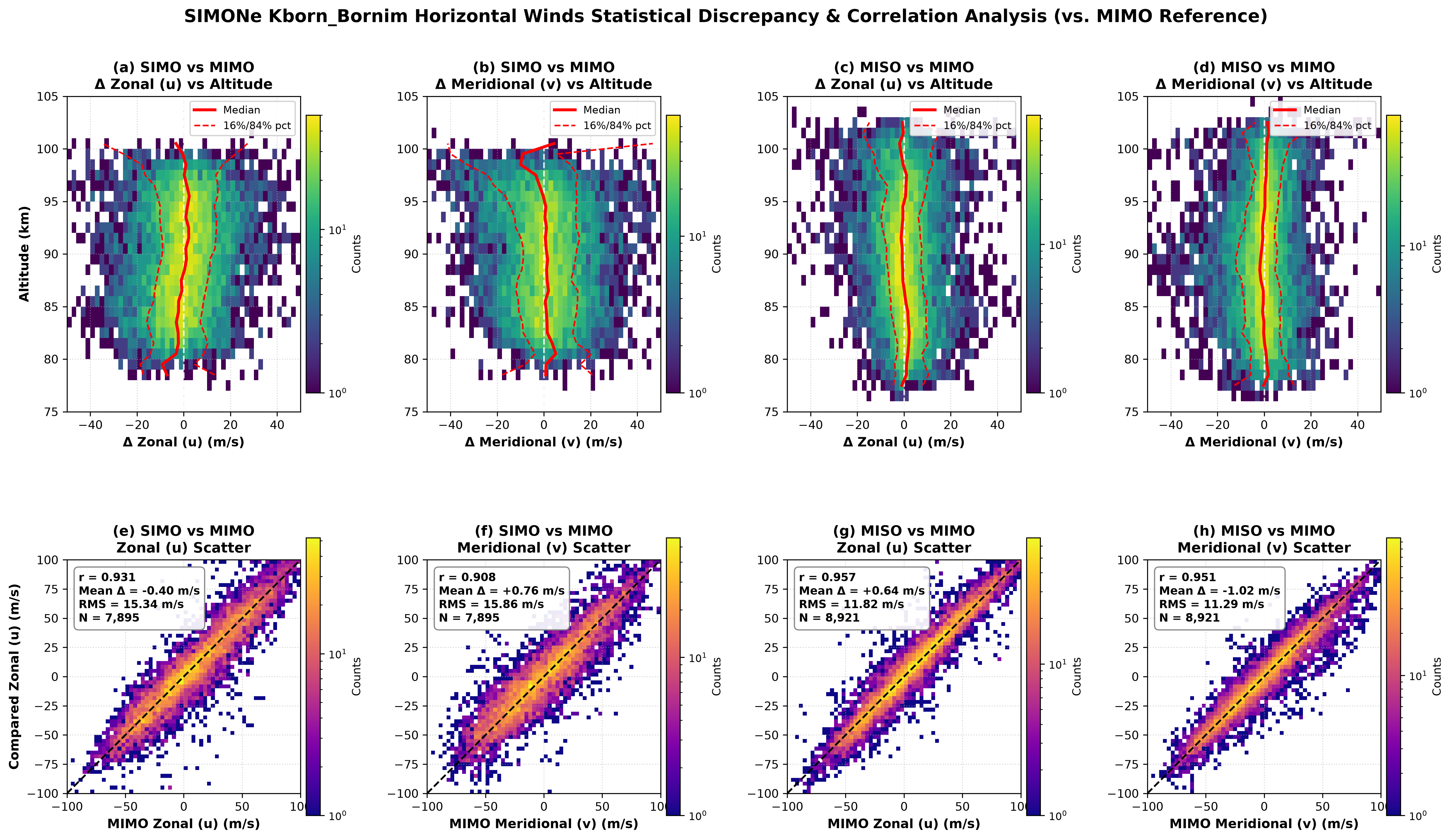}
    \caption{Statistical comparison of SIMO and MISO horizontal winds with coupled MIMO. (a--d) Altitude distributions of zonal and meridional wind differences; solid and dashed red curves show the median and 16th/84th percentiles. (e--h) Paired-wind distributions with the one-to-one line, correlation coefficient $r$, mean difference, RMS difference, and sample count. Differences are defined as the compared mode minus coupled MIMO.}
    \label{fig:mimo_wind_statistics}
\end{figure}

The statistical comparison in Figure~\ref{fig:mimo_wind_statistics} shows negligible mean biases ($|\overline{\Delta}|\lesssim1$~m~s$^{-1}$). MISO agrees most closely with coupled MIMO, with correlations of 0.957 and 0.951 and RMS differences of 11.82 and 11.29~m~s$^{-1}$ for the zonal and meridional components, respectively. The corresponding SIMO correlations are 0.931 and 0.908, with RMS differences of 15.34 and 15.86~m~s$^{-1}$.

\FloatBarrier

\section{Incoherent MIMO Improvements}
\label{sec:incoherent}

Incoherent MIMO combines information from links that do not necessarily observe the same target at the same range and time. Its benefit, therefore, comes from increasing the number and diversity of independent measurements rather than from phase-coherent target localization. Two developments are presented here. First, an iterative decoder separates simultaneous signals from spatially separated transmitters using their distinct codes, allowing more links to operate in the same frequency band. Second, sparse complex spectra compression preserves the channel-level amplitude and phase needed for later analysis while greatly reducing the volume of continuously recorded data.

\subsection{Description of the Multi-Transmitter Decoding Procedure}
\label{sec:decoder}

\begin{figure}[htbp]
  \centering
  \includegraphics[width=\textwidth]{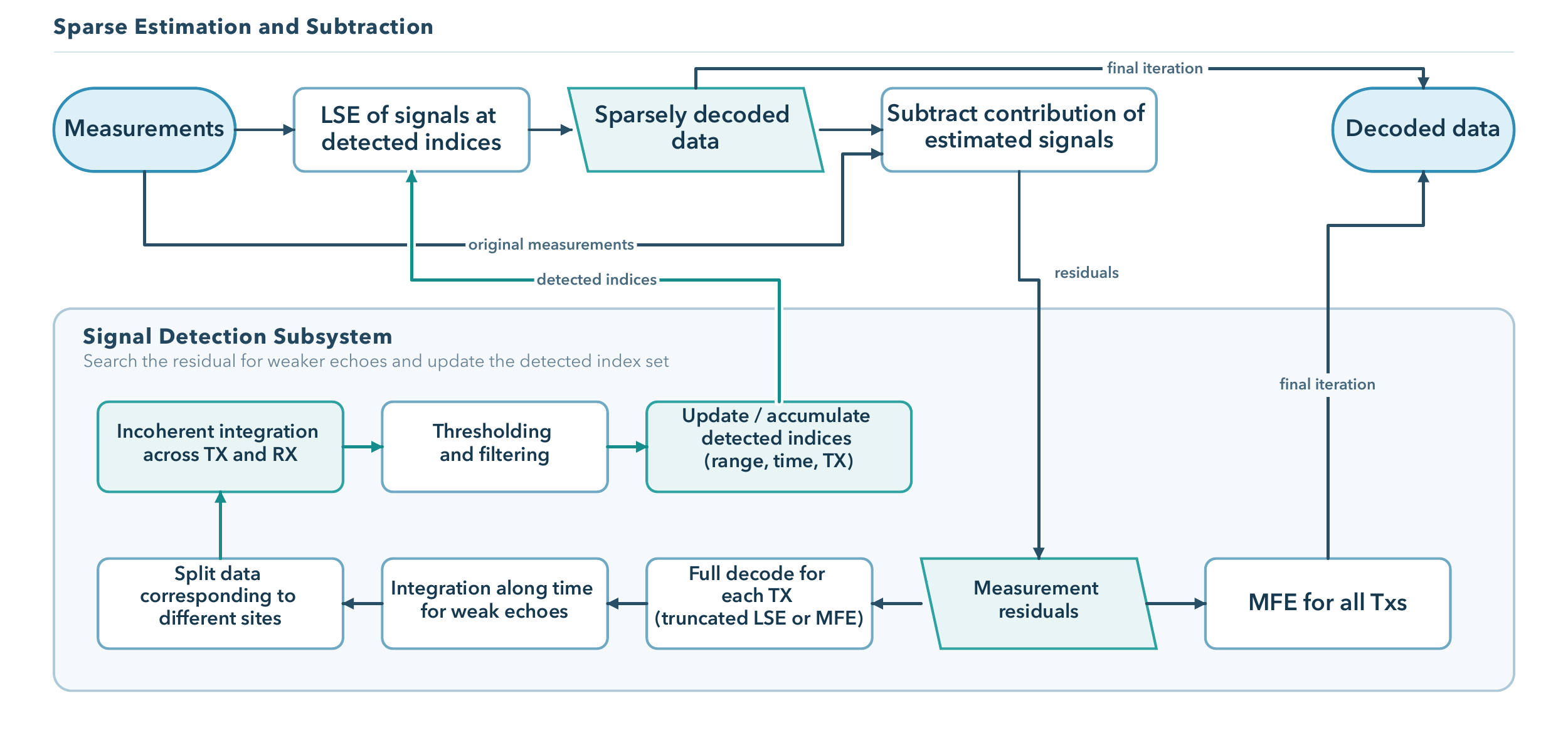}
  \caption{Iterative multi-transmitter decoding and signal-detection
  procedure. Candidate signals are estimated at the currently detected
  indices and subtracted from the original measurements. The resulting
  residuals are searched for additional weak echoes by independently decoding
  each transmitter, integrating the detections, and updating the active set of
  range--time--transmitter indices. The updated indices return to the LSE
  block so that all active signal amplitudes are re-estimated jointly.
  After the final iteration, sparse signal estimates and matched-filter-decoded
  residuals are stored separately within the decoded-data product.}
  \label{fig:multi-tx-decoding}
\end{figure}

Figure~\ref{fig:multi-tx-decoding} summarizes the iterative decoding procedure
used to separate signals transmitted simultaneously by multiple transmitter sites.
The method alternates between estimating signals on a sparse set of indices
and inspecting the unexplained measurement residuals for additional echoes.
Its principal components are described below.

The waveform set must have sufficiently low cross-correlation across the network, not only within each six-element transmitting array. For the two SIMONe Germany transmitters considered here, all 12 element codes are designed jointly so that signals from different sites remain distinguishable in decoding. Building on the sparse recovery method of \citeA{urco+etal-2019b}, we fit signals from both sites jointly and search the residual for additional echoes from either site. Without adequate code separation, energy from a remote transmitter can appear as a local code sidelobe.

\subsubsection{Sparse signal estimation and subtraction}

The procedure begins with the original complex measurements. Given a current
set of detected indices, a least-squares estimate (LSE) is calculated for the
corresponding signal amplitudes. The indices identify the relevant range,
time, and transmitter samples. Because estimation is restricted to this
active set, the result is a sparsely decoded representation of the data.

The contribution predicted by the estimated signals is then subtracted from
the original measurements,
\begin{equation}
  \mathbf{r}^{(k)}
  = \mathbf{y}-\mathbf{A}_{\mathcal{I}^{(k)}}
    \widehat{\mathbf{x}}_{\mathcal{I}^{(k)}},
\end{equation}
where $\mathbf{y}$ denotes the measurements, $\mathcal{I}^{(k)}$ is the active
index set at iteration $k$, $\mathbf{A}_{\mathcal{I}^{(k)}}$ is the associated
multi-transmitter measurement matrix,
$\widehat{\mathbf{x}}_{\mathcal{I}^{(k)}}$ is the least-squares estimate of
the complex signal amplitudes at those indices, and $\mathbf{r}^{(k)}$ is the residual.
This subtraction removes the contribution of signals already explained by
the current model and exposes weaker components that may have been masked by
stronger echoes.

\subsubsection{Signal-detection subsystem}

The measurement residuals enter the signal-detection subsystem shown by the
shaded box. Its stages are:

\begin{enumerate}
  \item \textbf{Full decoding for each transmitter.}
  Each transmitter code is applied separately to the residual measurements.
  The diagram allows either a truncated LSE decoder or a matched-filter
  estimator (MFE), depending on the desired computational cost and decoding
  accuracy.

  \item \textbf{Integration along time.}
  Temporally adjacent samples are integrated to improve the detectability of
  weak echoes that are not sufficiently strong in a single sample.

  \item \textbf{Separation by site.}
  Decoded data associated with the different measurement sites are separated
  so that the spatially distributed observations can be combined consistently.

  \item \textbf{Incoherent channel integration.}
  Detection power is accumulated across the available transmitter and
  receiver channels. Incoherent integration avoids requiring phase coherence
  between different sites while increasing the effective detection SNR.

  \item \textbf{Thresholding and filtering.}
  The integrated detection statistic is thresholded, and detections failing
  the applicable range, time, or quality filters are rejected.

  \item \textbf{Active-set update.}
  Accepted range--time--transmitter indices are accumulated into
  $\mathcal{I}^{(k+1)}$. This updated index set is returned to the LSE stage,
  closing the iterative feedback loop.
\end{enumerate}

\subsubsection{Iteration and final decoded product}

The updated indices are used to estimate a new sparse signal model, which is
again subtracted from the unchanged original measurements. Reusing the
original measurements prevents subtraction errors from being recursively
treated as new input data. The detect--estimate--subtract cycle continues
until the prescribed final iteration or another convergence condition is
reached.

At the final iteration, the sparsely decoded signal estimates are written to
the decoded-data product. The final measurement residual is decoded with the
matched-filter estimator and stored separately within the same product.
This residual product contains the matched-filter-decoded
measurements minus the matched-filter response of the fitted sparse model.
Users can include or exclude this component, which may contain weak echoes
not selected by the sparse decoder. The two stored outputs distinguish
estimated signal amplitudes at active indices from decoded measurement content
not explained by the final sparse model.

\begin{figure}[!htbp]
    \centering
    \includegraphics[width=\textwidth]{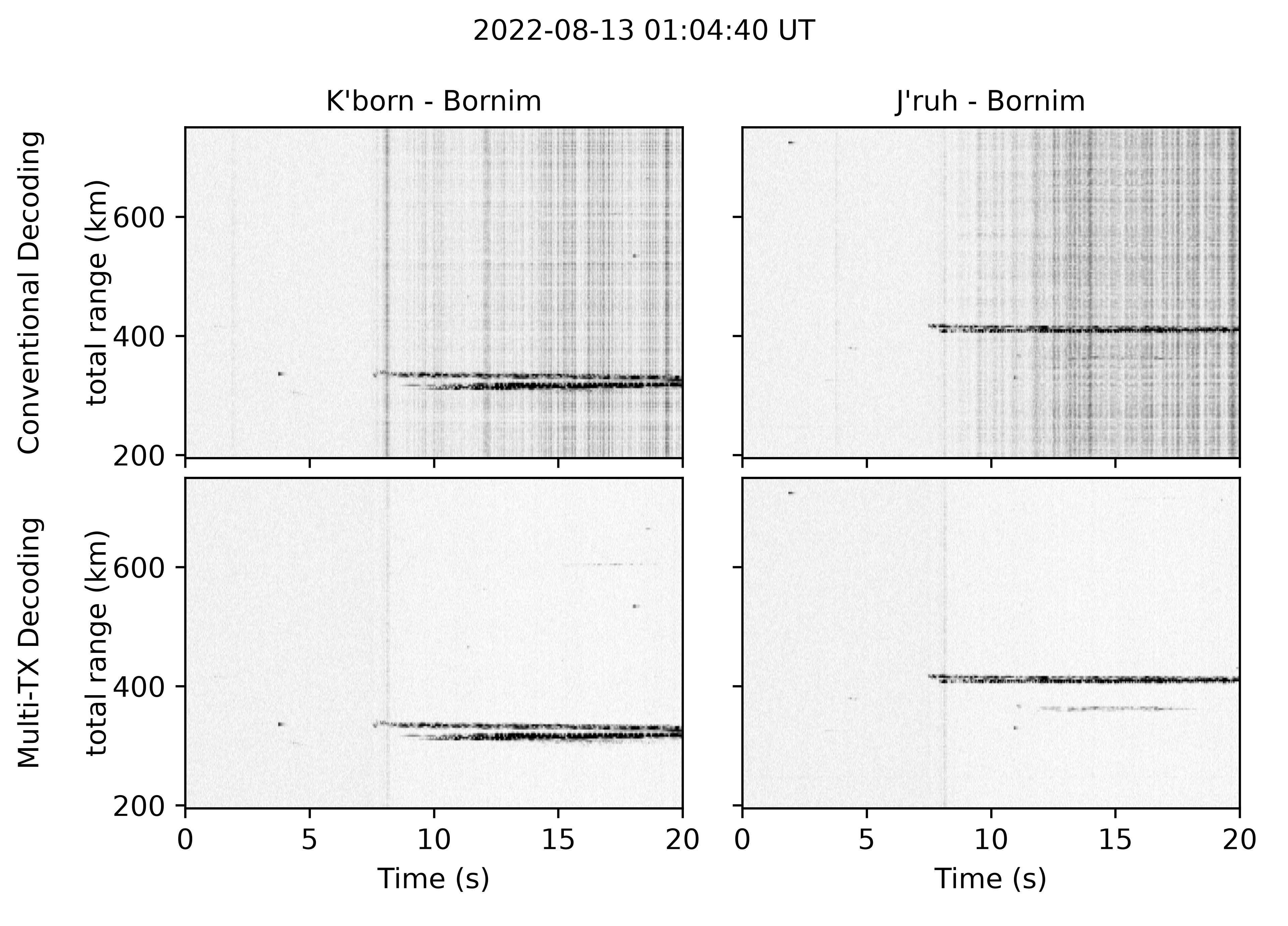}
    \caption{Range--time intensity for the Kühlungsborn--Bornim (left) and Juliusruh--Bornim (right) links decoded from simultaneous transmissions with distinct codes. Conventional single-transmitter decoding (top) leaves vertically extended cross-code sidelobes from strong echoes on the other link. Iterative multi-transmitter decoding (bottom) suppresses these artifacts and reveals weaker echoes. The panels show decoded intensity, not the least-squares measurement residual.}
    \label{fig:rtidecoding}
\end{figure}

Figure~\ref{fig:rtidecoding} illustrates the two-transmitter decoding improvement at Bornim. In the conventional products, strong echoes from one link generate extended sidelobes in the decoded product of the other. Joint iterative estimation removes much of this structured interference and makes weak specular-meteor echoes easier to distinguish, increasing the usable detection yield. The principle is analogous to multiuser detection in communications: distinct known waveforms share a channel, and joint estimation separates their contributions more effectively than treating the other transmitters as interference. The same active-set procedure can be extended to additional transmitter sites provided that their codes and timing preserve adequate waveform separation.

\subsection{Sparse complex spectra compression}

SMRs are normally optimized for short-lived, intense meteor echoes from which MLT winds and mean temperatures are derived \cite<e.g.,>[]{hocking+etal-2001,holdsworth+etal-2004,chau+etal-2019}. Their raw voltages also contain echoes from longer-lived atmospheric and ionospheric irregularities, but retaining continuous multichannel voltage data is generally impractical. We therefore developed a sparse complex spectra compression (SCSC) procedure that exploits the sparsity of the targets in range and Doppler frequency. SCSC retains the complex samples in detected range and Doppler bins, preserving the amplitude and phase required for interferometry, beamforming, and reconstruction with shorter time windows.

SCSC reduces storage by approximately 90--98\% relative to continuous recording of raw complex voltages, depending on how many range and Doppler bins pass the detection threshold. For example, at a MISO receiver with one dual-polarized antenna, continuous recording requires a total of 138~GB per day for both polarization channels combined. A 90\% reduction would leave $138 \times 0.10 = 13.8$~GB per day, and a 98\% reduction would leave $138 \times 0.02 = 2.76$~GB per day.

SCSC is not intrinsically limited to incoherent MIMO. It is included here because targets such as polar mesospheric summer echoes, the equatorial electrojet, other E-region irregularities, and non-specular meteor trails can benefit from all-sky observations along multiple viewing directions. More generally, SCSC is applicable to coherent-scatter radars when the targets of interest are sparse in range and Doppler frequency. It reduces storage requirements while retaining the selected complex samples needed for subsequent processing.

\begin{figure}[htbp]
  \centering
  \includegraphics[width=\textwidth]{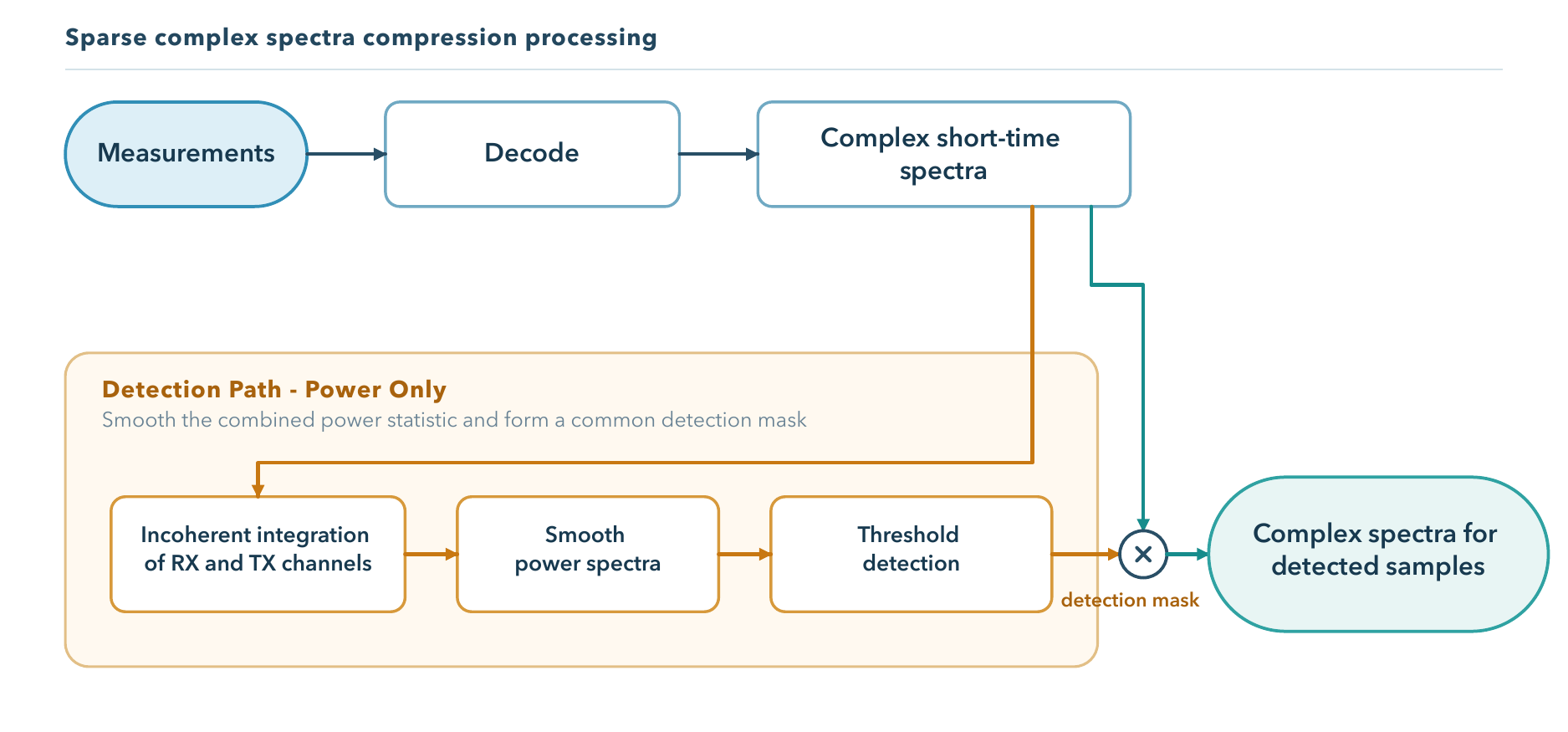}
  \caption{Overview of the SCSC approach. The
  decoded measurements are converted into channel-resolved complex
  short-time spectra. A detection branch combines receiver and transmitter
  powers incoherently, smooths the resulting power spectrum, and applies a
  threshold. The detected indices are then used to select samples from the
  original complex spectra, thereby retaining their amplitude and phase.}
  \label{fig:spectra-analysis-overview}
\end{figure}

Figure~\ref{fig:spectra-analysis-overview} summarizes the transformation of
the radar measurements into complex spectral samples suitable for subsequent
analysis. The procedure deliberately separates the calculation of a robust
detection statistic from the preservation of the complex, channel-resolved
data.

\subsubsection{Decoding and complex short-time spectra}

The measured radar voltages are first decoded to separate the contributions
associated with the transmitted waveforms. A short-time spectral transform is
then applied to every receiver--transmitter channel. Denoting the result for
receiver $r$ and transmitter $t$ by
\begin{equation}
  X_{r,t}(q,\nu),
\end{equation}
where $q$ identifies the applicable range--time sample and $\nu$ is the
spectral-frequency bin, each value remains complex. Consequently,
$X_{r,t}$ retains both the signal amplitude and the phase information needed
for later coherent processing, such as interferometry or beamforming.

\subsubsection{Incoherent power integration and smoothing}

One copy of the complex spectra enters the detection branch. The power in
each receiver--transmitter channel is
\begin{equation}
  P_{r,t}(q,\nu) = \left|X_{r,t}(q,\nu)\right|^2.
\end{equation}
These powers are combined incoherently across the available channels. For an
unweighted average, the resulting statistic is
\begin{equation}
  P_{\mathrm{inc}}(q,\nu)
  = \frac{1}{N_{\mathrm{R}}N_{\mathrm{T}}}
    \sum_{r=1}^{N_{\mathrm{R}}}
    \sum_{t=1}^{N_{\mathrm{T}}}
    \left|X_{r,t}(q,\nu)\right|^2,
\end{equation}
although a sum or a weighted average may be used without changing the
structure shown in the diagram. Because powers rather than complex voltages
are combined, this stage does not require phase alignment between channels.

The integrated power spectrum is then smoothed to reduce isolated
fluctuations and make persistent spectral features easier to detect. In
general form,
\begin{equation}
  \widetilde{P}(q,\nu)
  = \mathcal{H}\!\left\{P_{\mathrm{inc}}(q,\nu)\right\},
\end{equation}
where $\mathcal{H}$ represents the selected smoothing operation over the
relevant spectral or sample dimensions.

\subsubsection{Threshold detection and retained output}

The smoothed power is compared with a detection threshold $\eta$, which may
depend on the estimated background level:
\begin{equation}
  D(q,\nu)
  = \begin{cases}
      1, & \widetilde{P}(q,\nu) > \eta(q,\nu),\\
      0, & \text{otherwise}.
    \end{cases}
\end{equation}
The binary mask $D$ identifies the samples accepted by the detection stage.
As indicated by the second branch in the diagram, the output is not the
smoothed power statistic itself. Instead, the accepted indices are applied to
the original complex short-time spectra:
\begin{equation}
  X^{\mathrm{det}}_{r,t}(q,\nu)
  = X_{r,t}(q,\nu)
  \quad \text{for all } (q,\nu) \text{ such that } D(q,\nu)=1.
\end{equation}
Thus, incoherent integration and smoothing are used only to obtain a robust
common detection decision. The final product preserves the complex spectra
for every receiver--transmitter channel at the detected samples, including
the phase relationships required by subsequent multistatic processing.

\begin{figure}[!htbp]
    \centering
    \includegraphics[width=.95\textwidth]{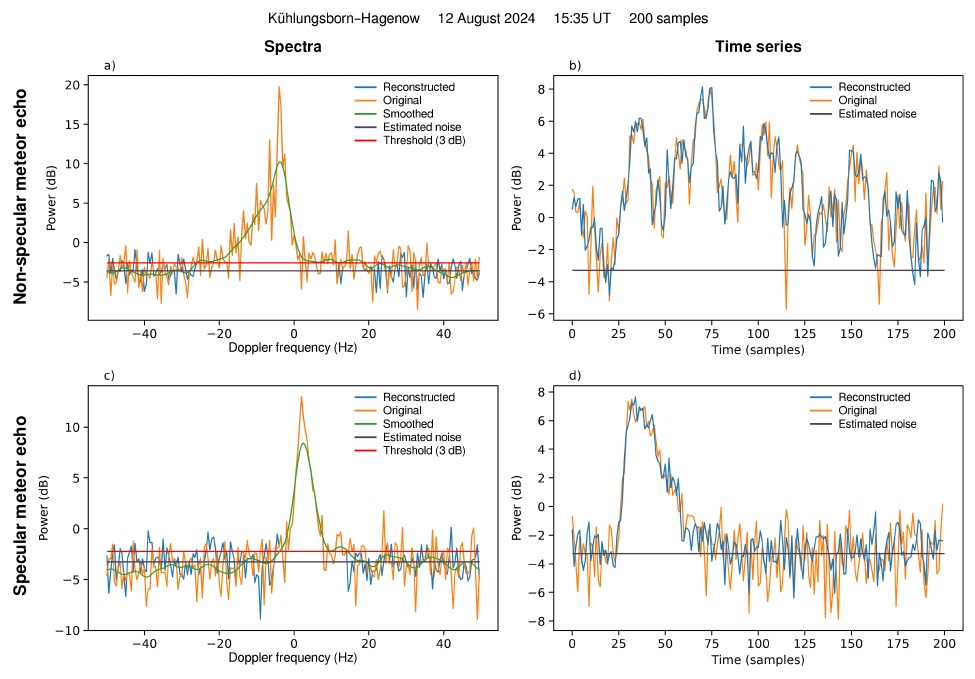}
    \caption{Sparse complex spectra compression for a non-specular meteor echo (top) and a specular meteor echo (bottom) on the Kühlungsborn--Hagenow link. Orange shows the original power and blue the reconstruction in both the spectra (a, c) and time series (b, d). The dark horizontal line marks the estimated noise level. The smoothed power spectrum (green) determines which bins exceed the detection threshold (red). We save the original complex samples at those bins. For reconstruction, the remaining bins are filled with noise at the estimated power level, so the time series can differ sample by sample.}
    \label{fig:reconstruction_time_series}
\end{figure}

Examples of original and retained spectra and their reconstructed time series are shown in Figure~\ref{fig:reconstruction_time_series}. The retained spectral samples reproduce both the broad and narrow echo examples. For time-series reconstruction, spectral bins without a retained signal are filled with random noise scaled to the measured noise power. The resulting complex time series enables subsequent analysis of short-lived non-specular meteor echoes and permits spectra to be re-estimated with shorter windows for rapidly varying E-region irregularities.

Saving channel-resolved complex spectra can also be more efficient than saving every precomputed auto- and cross-spectrum when many channels are present. The coherent SIMONe MIMO configuration, for example, has $N_{\mathrm{T}}N_{\mathrm{R}}=6\times5=30$ virtual channels; therefore, a full nonredundant covariance product would contain $N_{\mathrm{v}}(N_{\mathrm{v}}+1)/2=465$ auto- and cross-spectra per range--time sample, compared with 30 channel-resolved complex spectra.

\begin{figure}[!htbp]
    \centering
    \includegraphics[width=.95\textwidth]{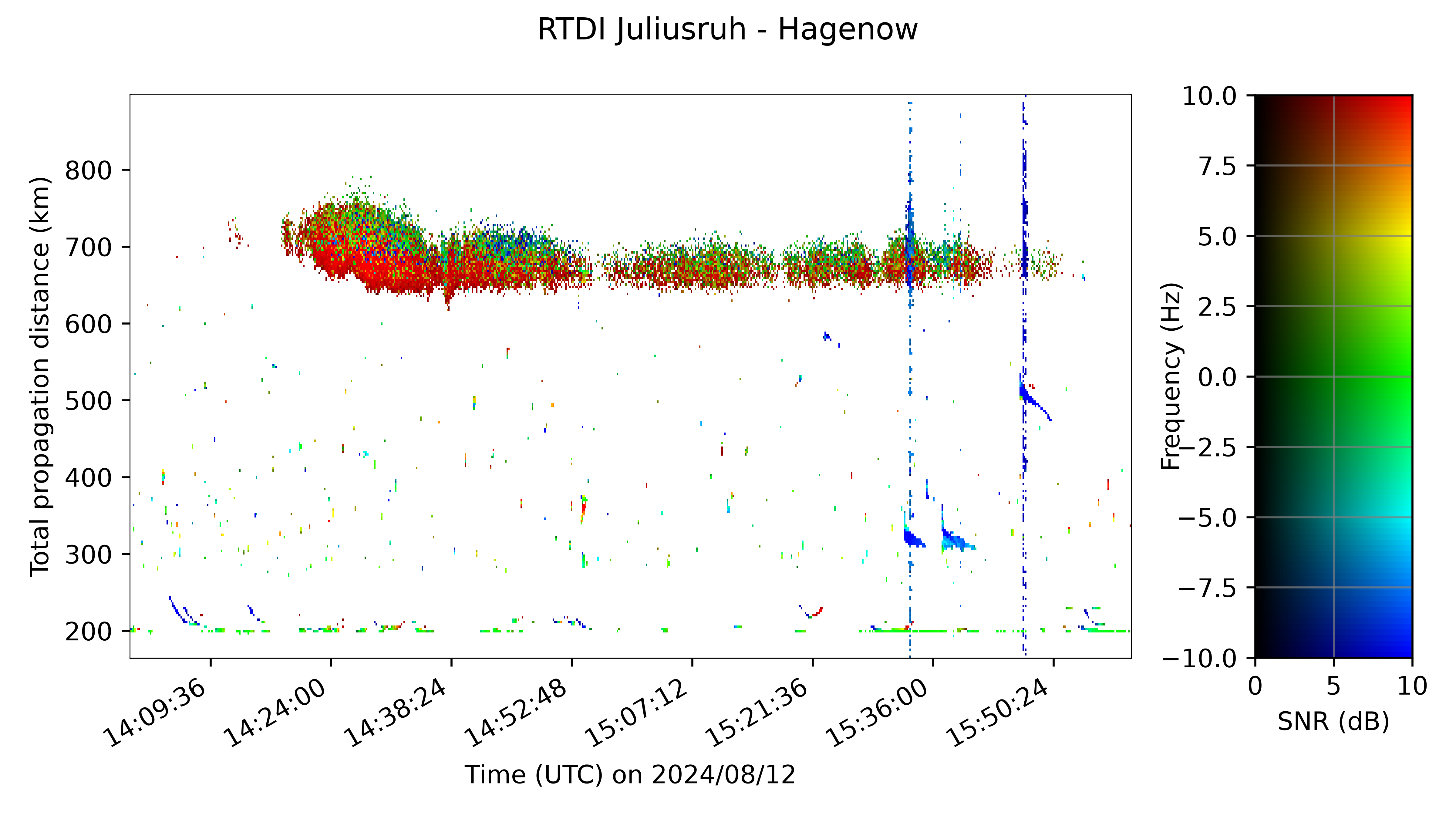}
    \caption{Range--time--Doppler intensity derived from SCSC data for the Juliusruh--Hagenow link on 12 August 2024. Hue represents Doppler frequency, and brightness represents SNR, as indicated by the two-dimensional color key. The product retains short specular-meteor echoes together with persistent layers and other range--time structures, illustrating the ability to investigate atmospheric and ionospheric targets beyond the standard meteor-event product.}
    \label{fig:reconstruction_rtdi}
\end{figure}

Figure~\ref{fig:reconstruction_rtdi} illustrates the broader target content retained by SCSC. In addition to numerous short, localized specular-meteor echoes, the range--time--Doppler product contains long-lasting layers near 650--730~km total path length consistent with E-region irregularities, compact sloping non-specular echoes, and strong echoes attributed to aircraft. Their distinct range, duration, and Doppler evolution demonstrate that SCSC preserves targets that would not be represented adequately by a conventional meteor-event list. Physical classification of individual structures requires supporting geometry and geophysical context and is left for target-specific analysis.

\FloatBarrier
\section{Discussion}
\label{sec:discussion}

The multistatic result differs from the usual monostatic MIMO argument. In a calibrated monostatic array, additional virtual baselines can improve angular resolution and potentially estimation accuracy. Here the two spatially separated arrays observe complementary parts of the bistatic volume. Coupled MIMO combines their phase information with measured range to obtain one location, avoiding the two incompatible bearings that can arise from separate MISO and SIMO solutions, particularly at low elevation \cite{chau+etal-2019}. The four processing paths are summarized in Figure~\ref{fig:mode-processing}. Incoherent network MIMO is a separate gain: distinct codes permit simultaneous links to sample a larger region, but those links generally observe different echoes.

For the 70--110~km, 3-dB meteor selection, coupled MIMO retains 240,667 detections versus 232,176 for MISO and 229,861 for SIMO (Figure~\ref{fig:smr_distributions}); its spatial distribution extends between and beyond the sites. These counts reflect the complete, mode-dependent detection and acceptance pipeline. Coupled MIMO must pass the elevation threshold at both sites, whereas MISO and SIMO require it only at their respective directional sites. On an otherwise identical candidate set, this stricter condition can only remove detections and therefore cannot, by itself, explain the larger coupled-MIMO count.

The Falcon~9 optical tracks provide a qualitative check: coupled-MIMO radar locations follow the observed region, while the late MISO segment shows increasing retrieved altitude relative to nearby optical tracks (Figures~\ref{fig:falcon} and \ref{fig:falcon_spatial}). Across the compared modes, position differences are generally below a few tens of kilometers and are much smaller for most echoes. Whether that is acceptable depends on the application: regional trajectory or large-scale wind studies may tolerate it, whereas altitude-resolved structure or fragment association may not.

SIMO has more low-elevation detections (Figure~\ref{fig:smr_distributions}) and broader relative geodetic discrepancies (Figures~\ref{fig:spatial_differences} and \ref{fig:dependence_differences}). Low-elevation geometry can amplify a given angular error into a larger position error. The transmitter antenna gain may also alter which echoes enter the sample, but the present analysis does not isolate that effect. Likewise, different centers of the sampled volume and interferometric offsets could both contribute to the wind differences; the figures do not quantify their separate contributions.

The Falcon~9 and specular-meteor results also show that geolocation performance cannot be represented by one configuration-wide uncertainty. At low elevation, the projected aperture shrinks, the PSF broadens, and a given angular error maps into a larger horizontal and vertical position error; decreasing SNR further increases the uncertainty of the phase-derived direction. Simulations presented by \citeA{clahsen-2018} show similar dependence on elevation angle and SNR, consistent with the published interferometric simulations of \citeA{vaudrin+etal-2018}. Any uncertainty assigned to geodetic latitude, longitude, or altitude should therefore be evaluated echo by echo and should propagate at least the directional uncertainty associated with elevation angle and SNR, irrespective of whether the solution is MISO, SIMO, independent MIMO, or coupled MIMO. Consequently, the fixed $5^\circ$ consistency threshold used here for independent MIMO is pragmatic rather than optimal. A future implementation should scale this tolerance with the elevation-dependent PSF width, SNR, and calibration uncertainty.

Phase calibration can also vary with elevation and azimuth \cite{chau+etal-2019}. Ground conductivity, ground planes and nearby metallic structures may affect the two sites differently. The distinct antenna layouts can also produce different mutual coupling. We cannot separate these effects from geometry and SNR with the present comparisons.

This interpretation is consistent with surveillance MIMO radar. Orthogonal transmitted waveforms create a virtual array and can improve angular identifiability and reduce sidelobes \cite{hassanien+vorobyov-2006}; direct or joint localization can then exploit range and angular measurements together rather than intersecting separately estimated bearings. SIMONe differs from conventional surveillance radar because meteor and plasma-trail echoes are transient, spatially distributed, and often observed with bistatic continuous-wave coded links, but the benefit of jointly constraining the transmit and receive manifolds is the same. Wider coverage can also be obtained with multiple pulsed SIMO links, as in the CONDOR system in Chile \cite{qiao+etal-2025}. A single transmitter can serve both a local receiver array and a remote receiver array, providing monostatic and bistatic views. That alternative requires additional infrastructure and retains the range--Doppler ambiguity constraints of the transmitted pulse sequence.

The same geometric concepts could be tested in multistatic pulsed meteor-radar networks operating at a common frequency when code, time, or another waveform diversity separates the transmitters. Consider two widely separated sites, A and B, whose reciprocal transmissions occur close enough in time to sample the same persistent meteor trail. Only such co-observed trails would provide paired A-to-B and B-to-A SIMO angle-of-arrival estimates, one at each site. These directions could be geolocated independently, analogous to the separate angular solutions used here, or fitted jointly with the applicable range measurements so that both viewing geometries describe a common target, analogous to coupled MIMO. This reciprocal, MIMO-like formulation could be tested with the Chinese multistatic pulsed-radar network described by \citeA{zeng+etal-2026}. Even when only SIMO views from different centers are available for the same meteors, geodetic uncertainty should increase toward low elevation as the projected aperture narrows and angular errors map into larger position errors. The extension is geometrical rather than a claim that a pulsed SIMO network forms the same element-level virtual array as coherent SIMONe MIMO.

The present detection stage integrates channel powers incoherently before the directional search. In sufficiently noisy data, steering and coherently integrating the $N$ elements for every trial direction would provide a nominal $\sqrt{N}$ amplitude-SNR gain relative to one element. Realizing that gain requires an all-sky search for every range--time sample and would exceed the computing budget of our current real-time system. Preliminary tests with a LOFAR-based receiver did not show a clear benefit because its lower dynamic range allowed decoding residuals from strong echoes to dominate the coherent sum. This limitation motivates adaptive searches that apply coherent processing only near candidates identified by the inexpensive incoherent detector.

For incoherent MIMO, network-wide waveform separation plays a role analogous to user separation in communications: simultaneous transmitters share time and frequency resources, and joint estimation removes strong decoded components before searching the residual for weaker ones. In surveillance radar, widely separated MIMO channels may provide multiple views of the same target and diversity against fading \cite<e.g.,>[]{fishler+etal-2006,haimovich+etal-2008}. The analogy is limited for SIMONe wind estimation because its distant links usually observe different meteors; diversity is obtained only after the individual Doppler velocities are combined in the geophysical inversion. Nevertheless, the shared-waveform principle permits efficient network growth and efficient use of the shared radio-frequency spectrum. SIMONe Germany currently operates two six-element transmitter arrays, two five-element receiver arrays, and seven single-antenna receiver sites, providing 18 links without assigning a separate frequency to every transmitter--receiver pair.

These capabilities broaden the science beyond routine meteor winds. Existing applications include multistatic wind retrievals \cite{urco+etal-2024}, meteor radio afterglows \cite{obenberger+etal-2026}, radar calibration using stratospheric balloons \cite{renkwitz+etal-2026}, and ionized trails generated during the atmospheric passage of hypersonic re-entry objects \cite{vierinen+etal-2026}. SCSC complements both MIMO modes by retaining sparse complex spectral samples rather than only event parameters, enabling later interferometry and target-specific analysis without continuous raw-voltage storage. More frequent or more extended echoes occupy more range and Doppler bins and therefore increase the stored volume.

SCSC can also help classify detections in meteor-event lists. Portions of coherent non-meteor echoes, including ground or ionospheric scatter \cite{kozlovsky+etal-2019}, may satisfy a standard meteor detector even though their Doppler velocities do not trace the background neutral wind. If retained without classification, these events can bias subsequent wind retrievals; if identified correctly, the same echoes become useful observations of other processes. A future classifier should therefore combine the usual event-level parameters with the range--time--Doppler morphology and channel-resolved spectral features preserved by SCSC.

The close agreement among the hourly mean winds retrieved with MISO, SIMO, and coupled MIMO should be interpreted as a basic consistency check rather than as the principal measure of the coherent-MIMO improvement. Spatial and temporal averaging can suppress the very differences that improved geolocation, expanded sampling area, and rejection of misclassified echoes are expected to produce. A more discriminating evaluation would incorporate the revised locations, additional coverage, echo-specific uncertainties, and improved target classification into HYPER wind-field retrievals \cite{urco+etal-2024}. In HYPER, the multistatic 1D wind projections are combined with physics-informed neural networks to derive the underlying wind fields. Such an analysis could assess changes in inversion conditioning, resolved gradients and small-scale structure, spatial coverage, and sensitivity to outliers, and would therefore be better suited than a comparison of mean winds to quantify the impact of these developments on wind products. This dedicated wind-field evaluation is beyond the scope of the present study and is left for future work.

\clearpage
\section{Conclusions}
\label{sec:conclusions}
Coupled multistatic MIMO combines transmitter and receiver phase information with measured bistatic range to obtain one echo location. For the January 2023 meteor observations, 240,667 detections met the 3-dB SNR, $10^\circ$ elevation and 70--110~km altitude criteria with coupled MIMO. This represents 3.7\% more detections than MISO and 4.7\% more than SIMO, with more continuous sampling between and beyond the sites. The hourly winds remained similar across modes. A matched-volume HYPER analysis would help assess the effect on resolved wind structure.

The Falcon~9 radar locations followed the optical ground track. At low elevation, the coupled altitude estimates agreed more closely with the optical tracks than the transmitter-only estimates. For both the re-entry and meteor echoes, differences among methods increased at low elevation. Echo-specific uncertainty estimates should account for elevation, SNR, array geometry and calibration. Iterative decoding reduced cross-code sidelobes from simultaneous transmissions, and SCSC preserved the complex spectra at selected bins while using approximately 90--98\% less storage than continuous recording of raw complex voltages.

\section*{Open Research Statement}

The Falcon~9 plasma-trail data and the January 2023 specular-meteor interferometric data are deposited in the Radar Service repository \cite{chau-2026SimoneData}. A public dataset DOI is planned following acceptance. The processing methods are described in this paper. No separate repository is provided for the analysis or figure-generation code.

\section*{Acknowledgments}
J. L. Chau and M. Clahsen acknowledge support from the European Office of AFOSR (EOARD) Grant FA8655-23-1-7017.
OpenAI Codex was used to assist with language editing, consistency checks and formatting of Figures~\ref{fig:falcon_spatial} and~\ref{fig:reconstruction_time_series}. The authors reviewed the output and take responsibility for the manuscript.

\section*{Conflict of Interest Disclosure}
The authors declare no conflicts of interest.

\clearpage
\interlinepenalty=10000

\end{document}